\documentclass[preprint,12pt]{elsarticle}

\usepackage{amsmath,amssymb}
\usepackage{graphicx}
\usepackage{subcaption}
\usepackage{booktabs}
\usepackage{algorithm}
\usepackage{algpseudocode}
\usepackage[colorinlistoftodos]{todonotes}
\usepackage{hyperref}
\usepackage{makecell}

\newcommand{\Where}[1]{\unskip\nobreak\hfil\penalty50\hskip1em\hbox{}\nobreak\hfill\mbox{\scriptsize\textsf{\textcolor{black!60}{#1}}}}
\newcommand{\GPU}{\Where{GPU}}
\newcommand{\CPU}{\Where{CPU}}
\newcommand{\MPI}{\Where{MPI}}
\newcommand{\DTH}{\Where{D2H}}
\newcommand{\HTD}{\Where{H2D}}

\journal{Journal of Computational Physics}

\begin{document}
 
\begin{frontmatter}

\title{GPU-native $h$-adaptive flux reconstruction via distributed linear tree coupled with an overset method for wall bounded turbulent flows}

\author{L. Wang}

\begin{abstract}
We extend single-GPU $h$-adaptive flux reconstruction (FR) method developed in our previous work~\cite{wang2024lintree} to mutli-GPU systems coupled with an overset approach to handle wall bounded turbulent flows with moving near-body grids. 
GPU-native algorithms are developed for distributed 2:1 balance and point-to-point data migration, in which the Hilbert space filling curve is used for online load balancing.
A level set based approach is developed for hole cut and reuse policy to save  computational cost on GPU hardware.
A static overset setup is presented to verify the correctness of the developed method for transitional flow over a sphere. A single blade  vertical axis wind turbine case is used to systematically analyze the efficiency of developed methods.
Performed per 100 steps for explicit SSP-RK3, the cost of adaptation is trivial, which takes less than 1\% of total time. And when done every 2 steps for implicit ESDIRK2, adaptation cost is still well below 3\%. 
For SSP-RK3, overset is a significant portion of runtime, where connectivity could reach 43.3\% of the runtime when the total number of solution points is small. Remarkably, our novel hole cut and reuse policy get hole-cutting cost well under 6\% for SSP-RK3 and under 0.5\% for ESDIRK2.
Overall, implicit time stepping dwarfs the cost of overset and mesh adaptation, where solver time at least makes up 93.5\% of the runtime for problems considered in this study.
\end{abstract}


\end{frontmatter}

\section{Introduction}
\label{sec:intro}

In~\cite{wang2024lintree} we built a single-GPU based $h$-adaptive flux reconstruction method 
via linear trees. There are two major directions we have been looking into, namely, a wall boundary treatment and a distributed tree.
 The former makes the approach capable of handling more realistic problems with the presence of wall boundaries and the latter makes the approach viable to big problems as we are in the era of massive parallelism.

We previously reviewed methods coupled with a Cartesian grid for wall bounded flows~\cite{wang2024lintree}.
In our endeavors of last few years, we attempted, for their simplicity, the volume penalty method~\cite{kou2022immersed}  
and shifted boundary method~\cite{MainScovazzi2018} developed for discontinuous Galerkin (DG) methods. The volume penalty immerse boundary method (IBM) is effectively first 
order and we observed poor performance for surface friction.  
The shifted boundary method (SBM) can recover a second order accuracy tested on a circular Couette flow. 
However, beyond second order, when coupled with a Cartesian staircase grid after near body hole cutting,
SBM suffers from severe instability and the near wall band has to be projected to $\mathbb{P}^1$
polynomial as the stability is directly tied to the distance terms in its Taylor expansion form and high order magnifies it.
Moreover, with a structured linear tree background mesh using isotropic mesh refinement, the approach is essentially unusable
even for a simple sphere geometry at a mild Reynolds number for higher order FR-DG methods.
The nested resolution within a tree leaf will blow up the RAM usage. High-order formulation constructed from leaf-exterior
resolution is more practical, such as finite difference or finite volume methods. We think an unstructured background mesh for SBM, coupled with FR-DG, is more suitable for moderate to high Reynolds number flows, where the background mesh should not only 
 be capable of static refinement or coarsening but
also able to move closer to the wall for the sake of stability. 
The above statement on resolution explosion also holds true for the cut-cell approach~\cite{ingram2003developments}, which in addition adversely introduces stiffness by the sliver elements
generated by cell cutting.

We, eventually, resort to the overset approach~\cite{steger1983chimera} to handle wall bounded external flows, in which a near-body boundary conforming grid encapsulates the wall geometry and outer domain is left to the background to resolve. And the conservation concern of overset method can be mitigated by high-order interpolation. Special treatment of shocks crossing the overset interface would still be warranted~\cite{Koprivaetal2022a, Koprivaetal2022b}.
What overset empowers is beyond resolving static wall geometries. It is particularly powerful for moving grids as the near-body grid and the computational domain are decoupled geometrically such that bodies are free to move. 
When coupled with linear tree, mesh adaptation on the linear tree is a natural extension. 
Adaptive refinement of off-body Cartesian systems inside overset frameworks has a long history.
Meakin~\cite{meakin1995adaptive} introduced adaptive refinement within systems of overset grids, where patches of different resolution overlap in the background.
Holst and Pulliam~\cite{holst2009overset} applied off-body solution adaptation to hovering rotors.
Wissink et al.~\cite{wissink2008helios} built a multi-code infrastructure with adaptive Cartesian
off-body grids. Brazell, Kirby, Sitaraman and Mavriplis coupled near-body solvers to a high-order
discontinuous Galerkin octree-based AMR off-body solver
\cite{brazell2016overset,brazell2016multisolver,brazell2017dgamr}, in which Topology Independent
Overset Grid Assembler (TIOGA) was developed and coupled with DG. Kirby et al.\
\cite{kirby2019windfarm} report an overset hp-adaptive approach at 44,928 cores with 86\% weak
scaling efficiency. For FR specifically, Crabill et al.~\cite{crabill2016moving,crabill2018directcut} developed a parallel direct cut algorithm for GPU computations integrated into TIOGA. Duan and Wang \cite{duan2019overset} developed high-order overset methods on moving grids for GPU hardware.

In overset methods, efficient hole cutting is one of the major challenges and a GPU-native approach further 
overwhelms. Crabill et al. developed a parallel direct cut method~\cite{crabill2016moving,crabill2018directcut}
for GPU-native computations. The developed approach heavily relies on multi-pass geometry filtering and a final round of signed distance check, which we, subjectively, found hard to follow and our ported version of TIOGA~\cite{crabill2018directcut} to PyFR~\cite{witherden2014pyfr}   was penalized non-trivially mainly due to intense CPU/host routing for data exchange
between PyFR and TIOGA led by the inherent incompatibility of their data layout.  Subsequently, the endeavors were aborted.
Notably, in~\cite{Horne2021gpu}, a  Gilbert-Johnson-Keerthi (GJK) algorithm is used for overlap detection after a round of filtering using bounded volume hierarchy based raytracing and collision detection for GPU computations.
We seek a conceptually simple and robust approach for GPU-based overset hole cutting which  can be easily coupled with our previous work on linear tree~\cite{wang2024lintree}. We acknowledge that tree-based algorithms are well developed for CPU hardware.
 Sundar et al.~\cite{sundar2008bottomup} and Sampath et al.~\cite{sampath2008dendro} developed parallel linear octrees with 2:1 balance. p4est~\cite{burstedde2011p4est} and t8code~\cite{burstedde2016tetsfc} supports forests of trees on different type of elements.
In particular,  space-filling curves~\cite{skilling2004hilbert,morton1966} are commonly used for load balance among ranks and their use for partitioning are surveyed in
\cite{bader2013sfc}. Routing mesh adaptation through host is doable and has been done for solvers running on GPU.
But the limitation of the host and device bandwith warrants a GPU-native implementation which minimize data movement between device and host.

The contribution of this work can be summarized on two fronts.
\paragraph{Distributed tree algorithms}
 We develop a distributed version of the GPU linear octree of \cite{wang2024lintree}. The Hilbert space filling curve is used for dynamic load-balancing and the data movement to host is minimized. Point-to-point data migration algorithms are also developed. Performed per 100 steps for explicit SSP-RK3, the cost of adaptation is trivial, which takes less than 1\% of total time. And when done every 2 steps for implicit ESDIRK2, adaptation cost is still well below 3\%. 
\paragraph{Overset methods}
An efficient and conceptually simple and robust hole cut and reuse policy is developed for overset coupling with the adaptive distributed tree. A level set function based on angle-weighted pseudonormals~\cite{baerentzen2005pseudonormal} of a closed surface is formulated with a margin for hole cut and reuse.
We jointly partition the near-body grid and background grid to improve the locality of data exchange between backgroud and overset grids in contrast to the per grid per communicator approach in~\cite{crabill2018directcut}.
Our novel hole cut and reuse policy get hole-cutting cost well under 6\% for SSP-RK3.

Overall, implicit time stepping dwarfs the cost of overset and mesh adaptation, where solver time at least makes up 93.5\% of the runtime for problems considered in this study. We note that the developed approach was tested on hardware where CUDA-aware MPI loses to host pinned memory  data exchange. We believe on advanced hardware, the developed methods will outperform the numbers reported here. On top of the developed methodology for distributed linear tree and overset, efforts on improve the efficiency of implicit methods are more rewarding as shown in our data.

The remainder of this paper is organized as follows. Section~\ref{sec:disc} briefly goes over the numerical methods we used for this study; Section~\ref{sec:tree} elaborates the parallel algorithms for 2:1 balance, connectivity discovery, dynamic load balancing, etc; Section~\ref{sec:overset} explains the level set based hole cut and reuse algorithms; Section~\ref{sec:results} demonstrate the correctness and efficiency of the developed methods. We conclude this work at the end.

\section{Background on numerical methods}
\label{sec:disc}
We are concerned with compressible Navier--Stokes equations. 
To avoid inflating the length of this documentation, we briefly go over the spatial discretization and time integration methods used
in this work which can all be found in our previous publications or documentations.
On the background mesh, each element is a leaf in the axis-aligned linear tree.
The elemental spatial information can be inferred from its Morton ID~\cite{morton1966, wang2024lintree}.
We use the flux reconstruction method with the Radau type correction function~\cite{huynh2007fr} which recovers nodal DG to 
discretize the equation dimension by dimension~\cite{wang2024lintree}. LDG method~\cite{cockburn1998ldg} is used for viscous terms.
The near-body mesh is solved by standard FR-DG formulation. 
The flux reconstruction has been extensively studied in literature~\cite{wang2009unifying, castonguay2013esfr} and
 one popular open-source implementation, PyFR, can be found 
in~\cite{witherden2014pyfr}.
One can refer to the detailed formulation of the developed FR-DG methods in our previous work~\cite{wang2026split}. 
The third order strong stability preserving explicit Runge--Kutta (SSP-RK3) method~\cite{shu1988efficient} 
and second order three stage explicit first stage, singly diagonally implicit RK (ESDIRK2)~\cite{kennedy2016dirk} are used for 
time integration.
A Jacobian-free Newton--Krylov method~\cite{wang2020comparison, wang2022nonlinear} is used to solve
 the nonlinear systems on GPU with a low-storage preconditioner. 
The discussion of the developed implicit method on GPU is deferred to future work.

Given the limited hardware, we use single precision computations for numerical methods.
Time stepping history are kept as double precision to avoid drifting in time which would lead to failure when the near-body geometry starts to move.

\section{The distributed linear octree}
\label{sec:tree}

\subsection{Morton encoding}
\label{sec:ob-keys}
The key of an octant at level $\ell$ with integer coordinates $x_a\in[0,2^{\ell})$ follows the Morton
encoding of \cite{wang2024lintree} in one 64-bit word,
\begin{equation}
  O(x,\ell) \;=\; 2^{\,n_b + d(\ell_{\max}-\ell)} \sum_{b=0}^{\ell-1}\sum_{a=0}^{d-1}
  \beta_b(x_a)\, 2^{\,db+a} \;+\; \ell ,
  \qquad n_b = \min\{\, n\ge 1 : 2^{n}-1 \ge \ell_{\max} \,\},
  \label{eq:ob-key}
\end{equation}
with $\beta_b(x)$ $b$-th bit of $x$ and axis~0 the least significant bit of each $d$-bit group. The
word limits the tree to $\ell_{\max}\le19$ in 3D and $29$ in 2D. To build deeper tree, wider integer could be used. 
However, we are interested in using a boundary conforming geometry for nearbody grids. 
The tree depth is not a limitation here since local small geometric features are captured by boundary conforming meshes
instead of the voxels, which is fundamentally different from IBM.
With $\lambda(O)$ the level field and $s(\ell)=n_b+d(\ell_{\max}-\ell)$, the two operations
used below are the parent and the finest-level first descendant,
\begin{equation}
  O^{\uparrow} = \bigl\lfloor O / 2^{\,s(\ell-1)} \bigr\rfloor 2^{\,s(\ell-1)} + (\ell-1),
  \qquad
  \mathrm{fd}(O) = O - \lambda(O) + \ell_{\max}.
  \label{eq:ob-parent}
\end{equation}
Note that these operations are all implemented through bit operations instead of arithmetic computations. 
A more intuitive explanation of how Morton encoding works can be found in~\cite{wang2024lintree}.

\subsection{Distributed 2:1 balance}
\label{sec:ob}
This algorithm leverages the bottom-up balance rule as developed in our previous work~\cite{wang2024lintree} which guarantees 2:1 balance of the distributed tree.
On a distributed tree the only new step is routing. A probe or searching key on the finest tree level whose covering leaf lies on
another rank is sent to that rank, which performs the split. The overall algorithm is documented in Algorithm~\ref{alg:ob-sweep}.
We remark that distributed tree completion is not considered in this work. Tree only needs to be completed once at the beginning. 
There is not much motivation to pursue a distributed tree completion algorithm.
The reason is that for FR-DG like methods, the internal nested solution points overweigh the tree algorithms heavily.
Even on the order of billions of solution points, 
the tree size is significantly smaller such that tree completion could be easily handled by a single rank and distributed to other ranks at the beginning of a simulation. For those \noindent\emph{placement tags} in every algorithm, \textsf{\scriptsize GPU} means kernel or device-to-device copy;
\textsf{\scriptsize CPU} means host code; \textsf{\scriptsize MPI} means a message, staged through pinned host memory;
\textsf{\scriptsize D2H}/\textsf{\scriptsize H2D} means the staging copies. A step tagged with two places does
both, the first being the dominant part. Here $\ell_{max}$ and $\ell_{min}$ are the maximum and minimum tree depth/level.
Rank ownership of a leaf is decided on the Hilbert curve, which will be discussed in Section~\ref{sec:lb-curve}. 
A split acts only on a leaf the rank owns and its children lie inside it, so the balance never moves
a leaf to another rank and never splits a sibling family across a cut.

As we stated in~\cite{wang2024lintree}, discontinuous finite element type of method only needs face connectivity
information. For a distributed tree, the ghost/halo layer of the tree serves the purpose of connecting distributed
parts of the complete tree. Algorithm~\ref{alg:faces} documents the procedure to build up the face connectivity and ghost discovery.
A ghost is a face trace, not a cell. The corresponding solver halo exchanges carries $n_v (p+1)^{d-1}$ values per remote face for the
solution and, for viscous runs, $d$ times that for the gradient.

\begin{algorithm}[H]
\caption{Distributed 2:1 balance on rank $r$.}
\label{alg:ob-sweep}
\begin{algorithmic}[1]
\Require $\mathcal{T}_r$ sorted and linear; cut array $c_0..c_P$ replicated on host and device; pinned staging buffers of the probe capacity, allocated with the tree pools
\For{$\ell=\ell_{\max}$ \textbf{down to} $\ell_{min}+2$}
  \State select the local leaves at level $\ell$; emit the $2^d-1$ searching-corner probes of each at $\ell_{\max}$, deduplicated per block \GPU
  \State split the probes into those that stay (owner $r$) and those routed to another rank \GPU
  \State read information counters, such as level count, probe count, stay and routed counts \DTH
  \If{routed probes exist} \CPU
    \State sort and remove duplicates using Hilbert order and identify owner boundaries by a lower bound against the cuts \GPU
    \State read the per-owner boundaries and the routed probes into the pinned send buffer \DTH
    \State list the destination ranks and counts from the boundaries \CPU
  \EndIf
  \State \textsc{Issend} to each owner that receives probes, \textsc{Improbe}/\textsc{Mrecv} into the pinned receive buffer, \textsc{Ibarrier} once the sends have matched (an empty level costs only the barrier) \MPI
  \State copy the received probes and append to the staying ones \HTD
  \State sort and deduplicate the union; for each probe, take the local leaf preceding its lower bound; if it is an ancestor at level $\le\ell-2$, split it towards the probe down to level $\ell-1$ \GPU
  \State read the number of cells added \DTH
  \State sort and linearise $\mathcal{T}_r$ \GPU
\EndFor
\end{algorithmic}
\end{algorithm}

\begin{algorithm}[H]
\caption{Face matching and ghost discovery.}
\label{alg:faces}
\begin{algorithmic}[1]
\State for each local face, form the same-level neighbour key and its finest first descendant is the probe; its owner from the device cut array; owner $\ne$ self: mark the face remote and compact (face, probe, owner) \GPU
\State copy the remote requests to the host \DTH
\State sort the requests by (owner, probe, face) \CPU
\State rendezvous round 1: asks (probe, local face) from the probe remote owners only \MPI
\State the owner finds the covering leaf of each received probe \Where{H2D, GPU, D2H}
\State answers go back point to point to the asking ranks, with the counts both sides already hold \MPI
\State classify local faces by lower bound plus ancestor test: conforming, non-conforming fine, non-conforming coarse, boundary \GPU
\State classify remote faces from the level of the returned key; neighbour index $=$ owned count $+$ ghost slot \Where{H2D, GPU}
\State coarse side of a hanging face: generate the $2^{d-1}$ sub-face probes \GPU
\State group the remotely owned sub-face probes by owner \Where{D2H, CPU}
\State rendezvous round 2, by the same ask and point-to-point answer, so one coarse face may draw on several ranks \MPI
\State per peer, the owner keeps each distinct (owned leaf, face) pair once, sorted; the requester keeps each distinct (remote key, mirrored face) pair once, sorted, and maps every ghost slot onto it \CPU
\State cross-check the distinct counts with each peer, aborting on every rank on a mismatch; derive the halo peer list \Where{MPI, CPU}
\State append ghost keys to the tree; remap the remote neighbour indices \Where{H2D, GPU}
\State exchange ghost blanking with the halo peers: pack, stage, send, land \Where{GPU, D2H, MPI, H2D}
\end{algorithmic}
\end{algorithm}

\subsection{Mesh adaptation and load balancing}
\label{sec:lb-curve}
\begin{algorithm}[H]
\caption{One adaptation event on the distributed tree.}
\label{alg:adapt}
\begin{algorithmic}[1]
\State mark refine/coarsen from the smoothness or truncation indicator; restrict levels to $[\ell_{\min},\ell_{\max}]$ \GPU 
\State copy the blank and band flags of the overset case to the device \HTD
\State apply the case restrictions in one kernel (forced adaptation rule; see Section~\ref{sec:results}) \GPU 
\State one all-sum of forced refine and coarsen marks, forced band refinements, band deficit, leaves marked to coarsen, and the leaf count  \Where{DTH, MPI, CPU}
\State refine marked leaves (split into $2^d$ children); coarsen complete sibling groups \GPU
\State read the number of children written by the refinement and of parents written by the coarsening\DTH
\State merge, sort, linearise; Algorithm~\ref{alg:ob-sweep} \Where{GPU, MPI}
\State curve keys and the curve order of the leaves by one radix sort; per-rank summary: the leaf count, the Morton keys of the first and last leaf in curve order, and their curve positions\GPU
\State read the summary values \DTH
\State one \textsc{Allgather} the number of topology changes so far \MPI
\State from the replicated summary every rank derives the generation check including the load report \CPU
\State build the old-to-new map \GPU
\State plan the load rebalance from the summary without applying it \Where{CPU, GPU, MPI}
\State apply the planned move: migration of Algorithm~\ref{alg:lb-migrate} if the plan changes a cut or moves a cell \Where{GPU, MPI}
\end{algorithmic}
\end{algorithm}

\begin{figure}[t]
  \centering
  \begin{subfigure}[b]{0.45\textwidth}
    \centering
    \includegraphics[width=\textwidth]{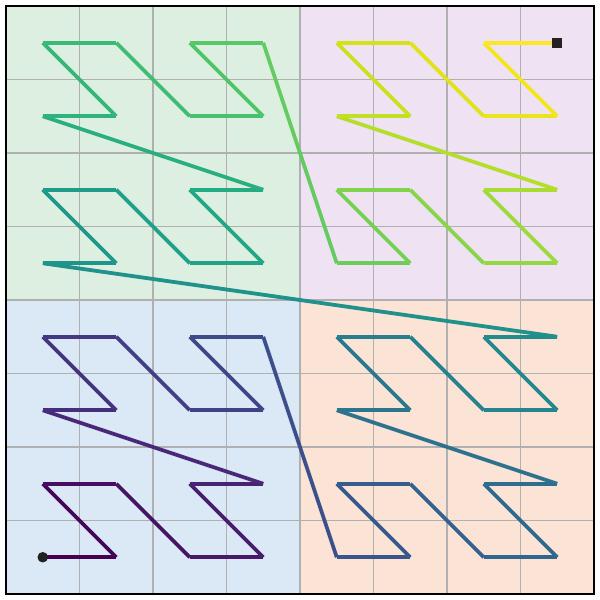}
    \caption{Morton (Z) order}
    \label{fig:sfc-morton}
  \end{subfigure}
  \hfill
  \begin{subfigure}[b]{0.45\textwidth}
    \centering
    \includegraphics[width=\textwidth]{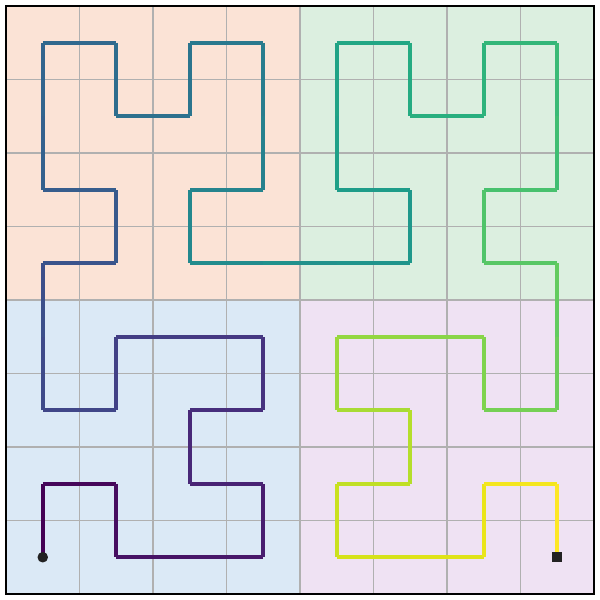}
    \caption{Hilbert order}
    \label{fig:sfc-hilbert}
  \end{subfigure}
  \caption{Morton and Hilbert orders of an $8\times8$ uniform mesh. Shading marks four equal parts
  along each curve, i.e.\ the ownership of four ranks; the line colour runs from the first cell
  (circle) to the last (square).}
  \label{fig:sfc}
\end{figure}

Algorithm~\ref{alg:adapt} is the extension of the previous developed single rank adaptation workflow~\cite{wang2024lintree} to distributed systems.
When adaptation happens, the load will inevitably become imbalanced. 
In this work, load balancing is a partition of a space-filling curve into $P$ contiguous intervals, one per
rank, recomputed from the current leaves and applied by migrating leaves and their data.
We use Hilbert space filing curve for mesh partitioning for its better data locality and ease of implementation on GPU.
In linear tree, leaves are stored in Morton order and owned along a Hilbert curve
\cite{skilling2004hilbert, bader2013sfc,burstedde2011p4est}. In Figure~\ref{fig:sfc} an intuitive comparison of the Morton order and Hilbert order demonstrates the motivation of using Hilbert SFC for mesh partition. In the following context, curve order is specifically referring to Hilbert curve position. The Hilbert curve position of
an octant $O$ is the Hilbert index $H$ of its first descendant $\mathrm{fd}(O)$ at resolution
$\ell_{\max}$, truncated to the octant's level,
\begin{equation}
  c(O) = \Bigl\lfloor H\bigl(\mathrm{fd}(O)\bigr) \big/ 2^{\,d(\ell_{\max}-\lambda(O))} \Bigr\rfloor
          \, 2^{\,d(\ell_{\max}-\lambda(O))},
  \label{eq:lb-probe}
\end{equation}
and since the Hilbert curve nests, all descendants of $O$ occupy one contiguous interval starting at
$c(O)$. A partition is a cut array $0=c_0\le c_1\le\dots\le c_P$ replicated on every rank, and
\begin{equation}
  \mathrm{owner}(O) = \max\{\, r\in[0,P) : c_r \le c(O) \,\},
  \label{eq:lb-owner}
\end{equation}

The cuts are the standard equal split of the curve-ordered leaves \cite{burstedde2011p4est}. Each rank
sorts its keys by curve position with one device radix sort of (curve key, index), the curve key being
the curve position with the level in its low bits so that it is unique per leaf. The target position of rank $q$ is the even share
$q\lfloor N/P\rfloor+\min(q,N\bmod P)$ of the $N$ leaves, in closed form on every rank. Every leaf weighs one and blanked leaves count as live ones, even though they do not participate in the right hand side computations. A weighted variant is used only once, by the joint partition with overset grids at setup to improve the locality of overset data exchanges. However, when adaptation is on, even weighting is used as the near-body mesh stays put on the initial rank. The partition-specific step is family aligned. That is to say, each cut is advanced, by at most $2^d-1$ positions, to the next position where the leaves on its two sides have
different parents. Subsequently, no sibling family is ever split between ranks and coarsening stays rank-local. 
A rank therefore holds at most
\begin{equation}
  n_q \le \lceil N/P \rceil + 2^d - 1
  \label{eq:lb-bound}
\end{equation}
leaves. 
Refinement and balance splits keep cuts family aligned, but coarsening does not. If the leaves before
a cut are the children of $S$ and the first leaf after it is a sibling $B$ of $S$, the family of $B$
straddles the cut once the children of $S$ coarsen into $S$.
The imbalance that triggers a repartition is
\begin{equation}
  I = \frac{P\,\max_r n_r}{\sum_r n_r},
  \label{eq:lb-imbalance}
\end{equation}
computed from the per-rank counts of solution points $n_r$ of the summary.
When $I > \tau = 1.15$, repartition is triggered.

Algorithm~\ref{alg:lb-migrate} moves the leaves and every field in a point-to-point pattern. It rests on one property of a Hilbert curve partition, namely, the cells a rank keeps are one contiguous range
of its curve order, so the cells that leave are a prefix and a suffix of it, and they leave for the
ranks whose new interval overlaps the rank's old one. When adaptation happens frequently, point-to-point data migration is vitally important for explicit methods and it improves the scalability of the developed methods. 
Our initial version follows the all-to-all design used in~\cite{wang2020dynamically} for a $p$-adaptive flux reconstruction method. It was penalizing the efficiency of SSP-RK3 but less troublesome for ESDIRK2.

\begin{algorithm}[H]
\caption{Point-to-point migration to new cuts.}
\label{alg:lb-migrate}
\begin{algorithmic}[1]
\Require device curve order $\sigma$ of the $n_r$ local leaves; old counts $O_q$ and new start positions $G_q$ of every rank; new cuts
\State set the new cuts; clear the ghosts \CPU
\State copy the new cuts to the device \HTD
\State plan, on every rank alike, with no count exchange: kept range $[a,b)$ of the curve order $=$ own old interval $\cap$ own new interval; send peers $q$ with counts $|$own old $\cap$ new of $q|$; receive peers $q$ with counts $|$old of $q\cap$ own new$|$ \CPU
\State each observer enlists the fields it migrates \CPU
\State flag the kept cells, select the source indices of the leaving and of the kept cells \GPU
\State pack the leaving cells into the flat device buffer, one record per cell \GPU
\State one copy of the leaving records into the pinned send stage \DTH
\State meanwhile pack the kept cells into the same flat buffer, device to device \GPU
\State \textsc{Irecv}/\textsc{Isend} of whole records with the planned peers only (a contiguous record type, counts in records) \MPI
\State one copy of the received records behind the kept ones \HTD
\State radix sort the received keys; place every cell by merging against the kept keys (binary search): its slot in the new Morton order; unpack keys and fields \GPU
\State notify every observer with kind \textsc{Migration} and the plan) \Where{GPU, CPU, MPI}
\end{algorithmic}
\end{algorithm}
  
\section{Overset coupling on the distributed tree}
\label{sec:overset}
The coupling follows published work~\cite{crabill2018directcut} using the artificial boundary approach for high-order FR-DG methods.
We focus on the components that are different from previous work.
We will partition both grids over the same communicator rather than one communicator orchestrates one grid as in the work of Crabill et al~\cite{crabill2018directcut}.  
Each near-body element is placed on the background Hilbert curve at its centroid, with the same
curve index as the octree, so the centroid falls in exactly one leaf's interval.
Each rank adds the weight of the centroids in its interval to the containing leaf,
The weights are degrees of freedom per element. 
The cut balances the sum, so the balance of each solver separately is given up. 
But the overset combination is balanced to the extent the simple weighting can reach. 
This partition strategy minimized the MPI communication for information exchange between the background grid
 and nearbody grid as donors and requestors are more likely to sit in the same rank.
When adaptation is activated, in repartition stage, only the tree is repartitioned such that this nice property could lose as more adaptation steps take place. Such choice is to avoid massive data movement in an adaptation event.

\subsection{Hole cutting}
\label{sec:holecut}

The hole is the set of background leaves that lie inside the near-body grid.
It is decided by the the signed distance evaluated at the background
solution points with respect to the cut surface $\Gamma$. A bounding-volume hierarchy (BVH) over
 the surface facets of the cutting face $\Gamma$ serves the nearest-facet query.
 The cutting face is simply the outer boundary of the near body grids.
In this work, we only consider rigid motion. With $\hat{\mathbf x}$ a point in the body frame, $\mathbf o$ the
pivot, $\mathbf c(t)$ the current position of the pivot and $\mathbf R(t)$ the rotation,
\begin{equation}
  \mathbf x = \mathbf c(t) + \mathbf R(t)\,(\hat{\mathbf x}-\mathbf o), \qquad
  \hat{\mathbf x} = \mathbf o + \mathbf R(t)^{\mathsf T}(\mathbf x-\mathbf c(t)).
  \label{eq:rigidmap}
\end{equation}
The nearbody BVH is constructed once at the beginning. Motion is applied by mapping
query points into the body frame with equation \eqref{eq:rigidmap}.
 We build straight facets from the face corner nodes only and a quadrilateral face is segmented into two triangles. 
Higher-order   face nodes are not used, which is different from the high-order segmentation used in~\cite{crabill2018directcut}. 
For the problem concerned in our work, a linear representation of the outer surface is sufficient.
We opt to make the BVH reside on each rank to reduce the complexity as the linear representation of the surface is 
trivial to store on device compared to dense data storage required by the high-order solvers.

B{\ae}rentzen and Aan{\ae}s~\cite{baerentzen2005pseudonormal} proved that for a closed, consistently oriented, 
manifold triangle surface, the angle-weighted pseudonormal gives the correct sign at every point, including points whose closest point
    is on an edge or a vertex.
The sign convention $\sigma$ is set so that $\phi>0$ is fluid, i.e.\ outside $\Gamma$. 
For a query point $\hat{\mathbf x}$ in the body frame, let $\mathbf p^\ast$ be the closest point of
$\Gamma$ and $f^\ast$ the facet that carries it. 
The signed distance is
\begin{equation}
  \phi(\hat{\mathbf x}) = \sigma\, s(\hat{\mathbf x})\, |\hat{\mathbf x}-\mathbf p^\ast|, \qquad
  s(\hat{\mathbf x}) = \begin{cases} -1, & (\hat{\mathbf x}-\mathbf p^\ast)\cdot\mathbf n_\kappa < 0,\\
                                     +1, & \text{otherwise},\end{cases}
  \label{eq:phi}
\end{equation}
where $\mathbf n_\kappa$ is the pseudonormal of the feature that contains $\mathbf p^\ast$.
A point exactly on the tangent plane of its closest feature, $(\hat{\mathbf x}-\mathbf p^\ast)\cdot\mathbf n_\kappa=0$, is taken as outside ($s=+1$). 
A feature whose summed normal vanishes falls back to the facet normal.

The nearest-facet queries use a linear bounding-volume hierarchy over the facet boxes, built as the
radix tree of Morton-sorted facet centroids \cite{karras2012lbvh}. Each rank builds it once on the
host and uploads it to GPU. 
For a leaf octant in the background, all solution points are subject to the check.
We define a buffer distance for the hole cutting as
\begin{equation}
  \ell = - m\,h_{min}
  \label{eq:cutlevel}
\end{equation}
where $m$ is the margin factor and $h_{min}$ is the finest octant size, the size of the incut band of elements. $m=2$ is used as the default value.
A leaf $e$ is blanked if and only if
\begin{equation}
  \phi\bigl(\hat{\mathbf x}_{e,s}\bigr) < \ell \quad \text{for every solution point } s,
  \label{eq:blankrule}
\end{equation}
where $\hat{\mathbf x}_{e,s}$ is the solution point mapped into the body frame by \eqref{eq:rigidmap}
at the frame of the cut. 
The choice of introducing a buffer distance is to avoid orphan node in the hole cutting process as the hole is naturally a staircase shape.

\begin{figure}[t]
  \centering
  \begin{subfigure}[t]{0.49\textwidth}
    \centering
    \includegraphics[width=\textwidth]{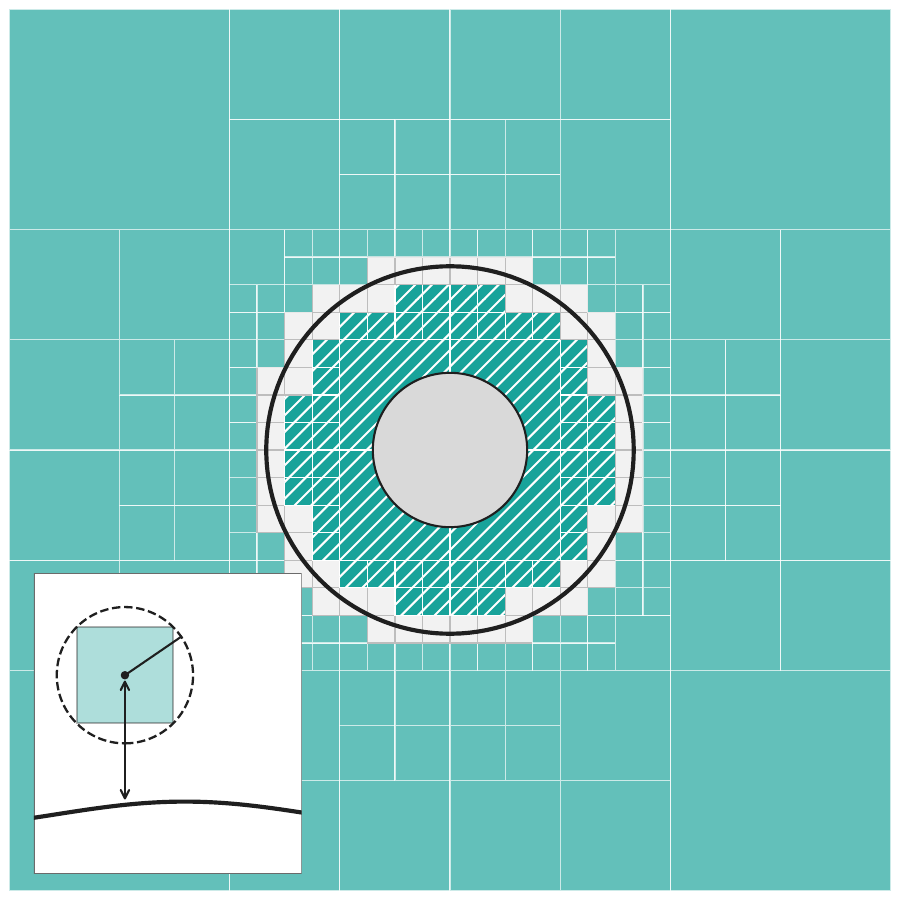}
    \caption{Cent box test}
    \label{fig:holecut-tier2}
  \end{subfigure}
  \hfill
  \begin{subfigure}[t]{0.49\textwidth}
    \centering
    \includegraphics[width=\textwidth]{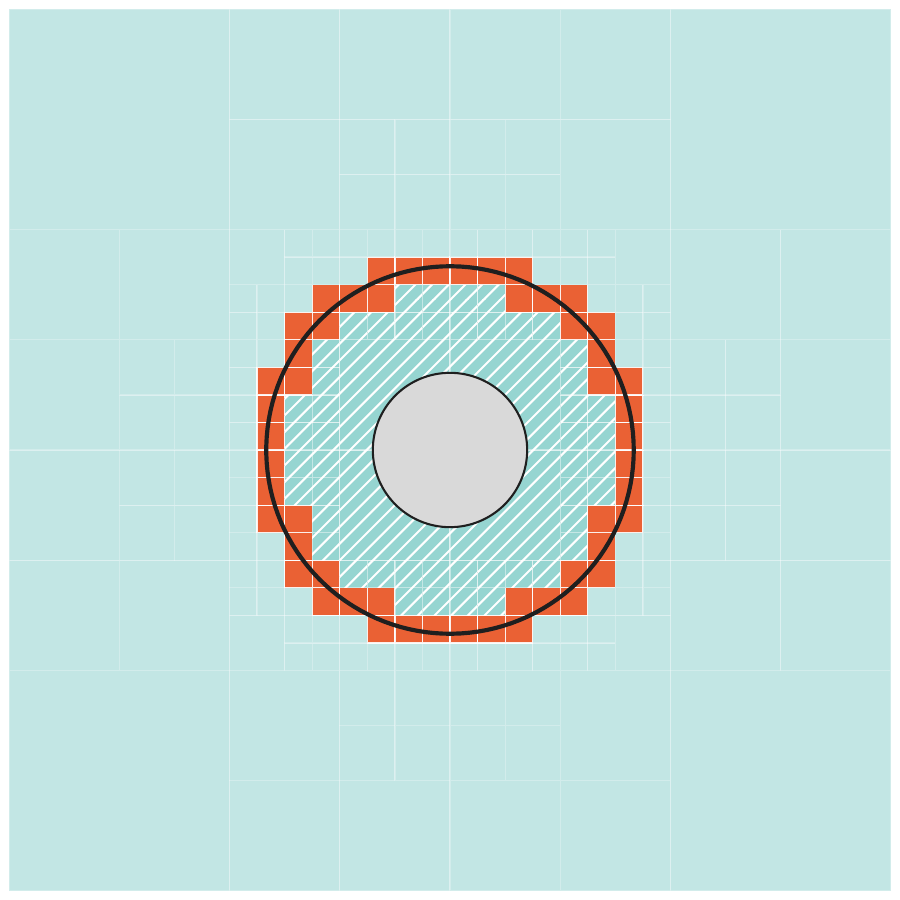}
    \caption{Per-point band}
    \label{fig:holecut-tier3}
  \end{subfigure}
  \caption{2 stage coarse-to-fine filtering. Grey cells are still open;
  full color marks the cells settled at the stage, faded color are those settled at an earlier
  tier, and hatching the hole side $\phi<\ell$.}
  \label{fig:holecut-tiers}
\end{figure}

The level set function is 1-Lipschitz
\begin{equation}
\vert{}\phi(x) - \phi(y)\vert{} \le \Vert{}x - y\Vert{}_2 \quad \forall x, y \in \mathbb{R}^n,
\end{equation}
which can be exploited for a 2-stage coarse-to-fine filtering of the hole cutting. We acknowledge the coarse-to-fine filtering is also a technology used 
by Crabill et al. in their work\cite{crabill2018directcut}, though the detailed execution is different.
In two 2-stage filtering,
we record a classification margin $\mu_e$ used by the gated re-cut of Section~\ref{sec:holefreeze}.
The 2-stage filtering is described in the following, as illustrated in Figure~\ref{fig:holecut-tiers}.
\begin{enumerate}
\item \emph{Center box test.} With $\mathbf c_e$ the center, $r_e$ the half-diagonal and
  $\phi_c=\phi(\hat{\mathbf c}_e)$, the cell is settled if $|\phi_c-\ell|>r_e$; then $b_e=[\phi_c<\ell]$
  and $\mu_e=|\phi_c-\ell|-r_e$. Since $\phi$ is 1-Lipschitz, every point of the cell lies on the same
  side of $\ell$ as its center. 
\item \emph{Per-point band.} The remaining cells are appended to a band list and decided by
  \eqref{eq:blankrule} at all solution points; $\mu_e=|\max_s\phi(\hat{\mathbf x}_{e,s})-\ell|$, the
  distance from the threshold of the point that decides the cell. 
\end{enumerate}

Algorithm~\ref{alg:holecut} documents the hole cutting workflow in local rank. 
Walking the BVH needs particular care as in GPU computing it could lead to severe thread divergence.
To resolve this issue, we record the BVH node visit for each cell center and use it as a key to sort
the band list later such that solution points in cells with similar efforts are processed together to avoid thread divergence.
 
\begin{algorithm}[H]
\caption{Device hole cut of the local leaves.}
\label{alg:holecut}
\begin{algorithmic}[1]
\Require local leaves $e=0..n-1$; body frame $F=(\mathbf c,\mathbf R,\mathbf o)$; cut level $\ell$; slot $k\in\{0,1\}$
\State one thread per leaf: decode key, center $\mathbf c_e$, half-widths, $r_e$; $\hat{\mathbf c}_e\gets F^{-1}(\mathbf c_e)$ in the body frame \GPU  
\State $\phi_c\gets\phi(\hat{\mathbf c}_e)$ by the float-box nearest-facet descent; record its node-visit count $v_e$ \GPU  
\If{$|\phi_c-\ell|>r_e$} \GPU
  \State $b_e^{(k)}\gets[\phi_c<\ell]$; $\mu_e\gets|\phi_c-\ell|-r_e$ (settled at the center) \GPU  
\Else
  \State append $e$ to the band list $\mathcal B$ with a warp-aggregated atomic (one atomic per warp) \GPU  
\EndIf
\State read $\mathcal B$ \DTH
\State sort $\mathcal B$ by $v_e$ in descending order\GPU  
\State one warp per $e\in\mathcal B$: lane $j$ evaluates $\phi(\hat{\mathbf x}_{e,s})$ for $s\equiv j \pmod{32}$; warp shuffles reduce the inside count and $\max_s\phi$ \GPU  
\State lane 0: $b_e^{(k)}\gets[\#\{s:\phi_s<\ell\}=(p+1)^d]$; $\mu_e\gets|\max_s\phi_s-\ell|$ rounded down to float \GPU 
\State copy slot $k$ to the host and write the host blank vector \Where{D2H, CPU}
\end{algorithmic}
\end{algorithm}

\subsection{Reusing the hole cut under motion}
\label{sec:holefreeze}

In our experiments of simulating the vertical axis turbine blade, the motion of near-body grid should not exceed half width of the incut background cells, i.e. $\frac{1}{2}h_{min}$.
This limit can hardly be reached by explicit methods and we only observe such limitation when an implicit method is used. 
With that, the hole cutting status is less likely to change much per time step when CFL number is small. 
Therefore, being able to reuse the hole cutting status instead of doing it per time step could 
substantially save the computational cost especially for explicit methods.

As in~\cite{crabill2018directcut}, for a multistage RK method, 
hole status at the initial $t_n$ and end of a time step $t_n + \Delta t_n$ are merged together.
And blanking and unblanking are needed to bridge the status change of a leaf. 
Each of the two cut slots ($k=0$ at $t_n$, $k=1$ at $t_n+\Delta t_n$)
keeps its own reference frame $F^{(k)}_{\mathrm{ref}}=(\mathbf c_{\mathrm{ref}},\mathbf R_{\mathrm{ref}})$,
the frame of its last full cut, and the margins $\mu_e$ of that full cut.
For the frame $F_j=(\mathbf c_j,\mathbf R_j)$ of a later cut of the same slot, define the separation
\begin{equation}
  \begin{gathered}
  \Delta_j = |\mathbf c_j-\mathbf c_{\mathrm{ref}}|, \qquad
  \chi_j = \sqrt{2\,(1-\cos\theta_j)}, \\
  \cos\theta_j = \operatorname{clip}_{[-1,1]}\!\Bigl(\tfrac12\bigl(\textstyle\sum_{ab}(\mathbf R_j)_{ab}(\mathbf R_{\mathrm{ref}})_{ab}-1\bigr)\Bigr),
  \end{gathered}
  \label{eq:separation}
\end{equation}
where $\sum_{ab}(\mathbf R_j)_{ab}(\mathbf R_{\mathrm{ref}})_{ab}=\operatorname{tr}(\mathbf R_j\mathbf R_{\mathrm{ref}}^{\mathsf T})$,
so $\theta_j$ is the angle of the relative rotation and $\chi_j=2\sin(\theta_j/2)=\|\mathbf I-\mathbf R_j\mathbf R_{\mathrm{ref}}^{\mathsf T}\|_2$.
For a fixed background point $\mathbf x$, \eqref{eq:rigidmap} gives
\begin{equation}
  \begin{gathered}
  \mathbf R_j\bigl(\hat{\mathbf x}_j-\hat{\mathbf x}_{\mathrm{ref}}\bigr)
   = -(\mathbf c_j-\mathbf c_{\mathrm{ref}}) + (\mathbf I-\mathbf R_j\mathbf R_{\mathrm{ref}}^{\mathsf T})(\mathbf x-\mathbf c_{\mathrm{ref}}),\\
  |\hat{\mathbf x}_j-\hat{\mathbf x}_{\mathrm{ref}}| \le \Delta_j + \chi_j\,|\mathbf x-\mathbf c_{\mathrm{ref}}|,
  \end{gathered}
  \label{eq:bodydisp}
\end{equation}
the displacement of the point in the frame in which the surface is fixed. The code accumulates the
separations as running maxima since the full cut, at which $D=X=0$,
\begin{equation}
  D_j=\max(D_{j-1},\Delta_j),\qquad X_j=\max(X_{j-1},\chi_j),
  \label{eq:runningmax}
\end{equation} 
and bounds the motion of every point of cell $e$ (center $\mathbf c_e$, half-diagonal $r_e$) by
\begin{equation}
  \epsilon_e = D_j + X_j\bigl(|\mathbf c_e-\mathbf c_{\mathrm{ref}}| + r_e\bigr).
  \label{eq:gatebound}
\end{equation} 
The cell is re-cut if $\mu_e\le\epsilon_e$ and keeps its stored classification otherwise.

We remark that no performance comparison was done compared to the parallel direct cut in the work of Crabill et al.~\cite{crabill2018directcut}.
The author found the approach was hard to follow when the author ported it to couple with PyFR, which is now a dead code on the author's GitHub page.
Conceptually, the author thinks the developed approach in this work is easier to follow.
The level set style hole cutting does have the advantage of simpler formulation of reusing hole cut.

\subsection{Donor search}
\label{sec:coupling}

An artificial boundary is the the boundary where information gets exchanged through flux points. 
These flux points are normally called fringe points~\cite{crabill2016moving, crabill2018directcut}. 
On the near-body grid, fringe points are on the outer boundary. 
On the background grid, fringe points are on the faces between blanked and unblanked leaves.
Donor search for fringe points on the background and near-body grids are done differently. 
To find the donor of background fringe points, a BVH is built for elements locally owned by a rank and 
these fringes points are sent to ranks than potentially own the donors. 
The question boils down to how we decide which rank would potentially own the donor. 
Specifically, the procedure can be broken down into steps in Algorithm~\ref{alg:donorsearch}.
One major difference of our algorithm is that we allow  multiple donors information to be received for a fringe point.
This consideration is caused by the float number truncation error where a fringe point could fall on the interface of two cells
and the float truncation error could not exactly distinguish. Note that Newton testing in donor search is done in double precision even though the main body is carried out in single precision.
The detailed acceptance procedure can be found in Algorithm~\ref{alg:donorsearch}.

One can leverage the property of Morton SFC curves to easily find the donor for fringe points on the near body. 
The background is a linear tree partitioned along the Hilbert SFC. Each rank holds the cutting tables of the curve. 
Therefore, any rank can exactly calculate from the cutting table which rank contains the donor in the background. 
Also coefficients for data interpolation can be exactly calculated based on the donor 
tree Morton ID which contains the anchor coordinates and level information.

\begin{algorithm}[H]
  \caption{Donor search for the background receptors with both grids partitioned.}
  \label{alg:donorsearch}
  \begin{algorithmic}[1]
  \Require receptor points $\mathbf x_i$, $i=0..n-1$, on rank $r$; near-body share $\mathcal E_r$
  with element BVH; body frame $F$; tolerance $\epsilon_b$
  \Statex \textit{once, at construction, after the partition is fixed}
  \State share box $B_r\gets$ padded bounding box of $\mathcal E_r$; gather all $B_r$ to get $B_q$ the global bounding box\CPU 
  \State voxelized $B_q$ by a uniform tree of level $L\gets$ from the global element count, clamped to $[1,10]$ \CPU  
  \State mark the level-$L$ cells of the padded near-body box overlapped by the node box of each
  $e\in\mathcal E_r$, padded by half the largest extent of $e$; gather the marks on every rank once
  \CPU  
  \Statex \textit{at every overset connect}
  \ForAll{$\mathbf x_i$}
    \State $Q_i\gets\{q:\ q$ marked the cell of $\mathbf x_i$ and $\mathbf x_i\in B_q\}$; if
  $Q_i=\emptyset$, stop the run \CPU 
  \EndFor
  \State send each $\mathbf x_i$ to every $q\in Q_i$  \CPU  
  \State on each receiving rank, copy the held points to the device \HTD
  \State one thread per held point: map $\mathbf x$ to the body frame, $\hat{\mathbf x}\gets
  F^{-1}(\mathbf x)$; walk the element BVH and count the candidates whose padded box contains
  $\hat{\mathbf x}$ \GPU 
  \State exclusive scan of the counts gives each point its candidate offset \GPU 
  \State one thread per held point: walk again and write the (point, candidate) pairs \GPU  
  \State one thread per pair: Newton inversion of the element map to get local barycentric coordinates $\boldsymbol\xi$ \GPU  
  \State one thread per held point: among converged pairs keep the largest $b=\min$ barycentric
  coordinate of $\boldsymbol\xi$, ties to the lowest global element index; claim only if
  $b\ge-\epsilon_b=10^{-10}$; build the interpolation row \GPU  
  \State copy claims and rows to the host \DTH
  \State return the claims point to point to the asking ranks, with counts both sides already hold
  \CPU  
  \ForAll{$\mathbf x_i$ on the asking rank}
    \State keep the claim with the largest $b$, ties to the lowest global element index; if none,
  stop the run \CPU  
  \EndFor
  \end{algorithmic}
  \end{algorithm}

\clearpage
\section{Numerical experiments}
\label{sec:results}
In this section, we use two examples to verify the developed solver and examine the efficiency of overset coupling with mesh adaptation via distributed tree. 
  All simulations were done on a single node with two Intel Xeon E5-2697~v4 processors (2.3~GHz, 18 cores
  each, 36 cores in total) and eight NVIDIA Tesla P100-PCIE-16GB GPUs. The cards have no NVLink.
   The software stack is CUDA~12.2 (driver 580.196.07) and Open MPI~5.0.3; one MPI rank drives one GPU, and ranks are bound to the
  socket of their card.
The power consumption was capped at 125W per card due to the circuit capacity in author's garage.

\subsection{Transitional flow over static sphere at $Re_D=3\,700$}
Transitional flow over static sphere at $Re_D=3\,700$~\cite{rodriguez2011sphere, bazilevs:sphere, pal:sphere, zhang:sphere, capuano:sphere} is a canonical case to verify the accuracy of implicit large eddy simulation. We consider $Ma=0.2$ in this discussion. 
We generated a quadratic tetrahedral near wall mesh with a surface resolution of $6\times24\times24$ quadrilateral sizing and each quadrilateral patch has 2 triangles. The near wall mesh was extruded to a outer shell of diameter 1D.
The height of first layer was 0.02D and there were 14 layers in the normal direction. The near-body grid had 290\,304 quadratic tetrahedral elements.
The domain size was $[-16,48]\times[-32,32]\times[-32,32]$ and the sphere was placed at the origin. Detailed background meshing can be found in Table~\ref{tab:sphere-tree}. And 
$\mathbb{P}^3$ solution polynomials were used on both nearbody and background grids with a total 43\,442\,176 and 68\,089\,344 solution points for the coarse and fine wake mesh.   
We simulated the flow for 300 convective time units and average were done for the last 200 convective time units. ESDIRK2 was used with time step $\Delta t = 0.05 D/U $ and the convergence tolerance for relative residual was set as $0.01$.
Simulation on the fine mesh took 17.1h and on the coarse mesh took 8.3h. No detailed timing results were collected as this is a static mesh. And overset connectivity related computation was only done at time step $t=0$.

\begin{figure}
\centering
\includegraphics[width=0.9\linewidth]{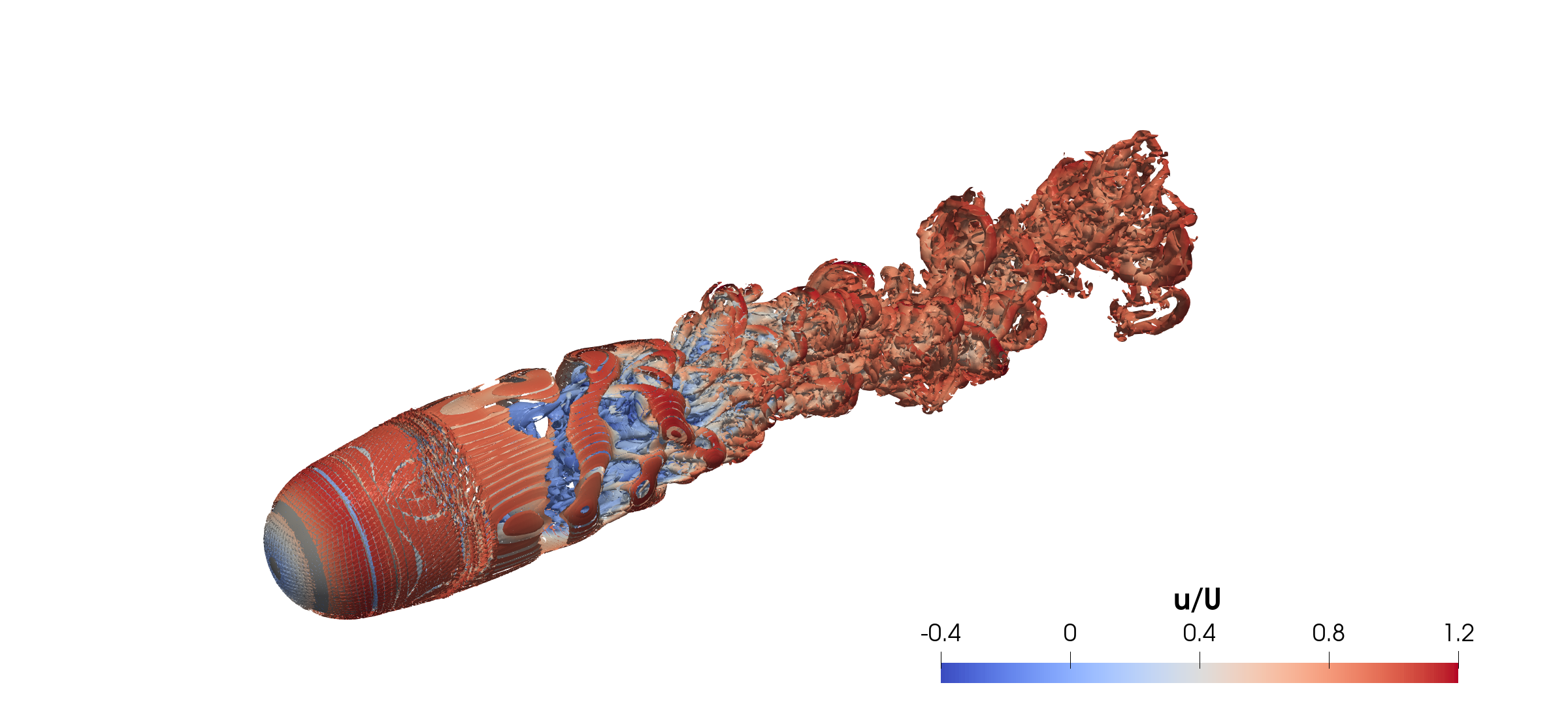}
\caption{$Q=1$ isosurface of the flow over static sphere at $Re_D=3\,700$ from the fine-wake mesh}
\label{fig:figsphereq1iso}
\end{figure}

\begin{figure}
  \centering
  \begin{subfigure}[t]{0.8\textwidth}
    \centering
    \includegraphics[width=\textwidth]{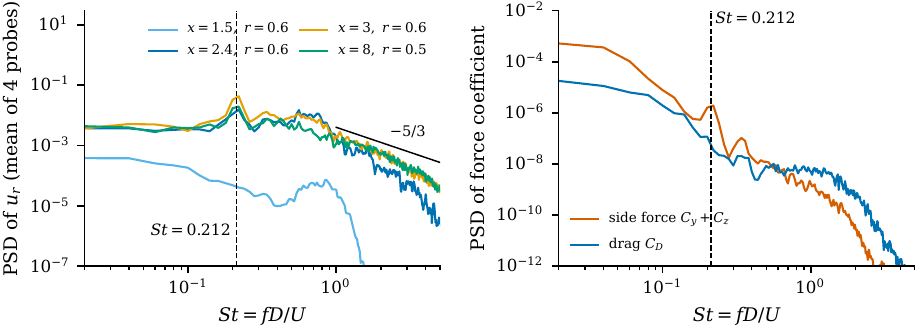}
    \caption{Coarse wake mesh}
    \label{fig:coarsewake_psd}
  \end{subfigure}
  \hfill
  \begin{subfigure}[t]{0.8\textwidth}
    \centering
    \includegraphics[width=\textwidth]{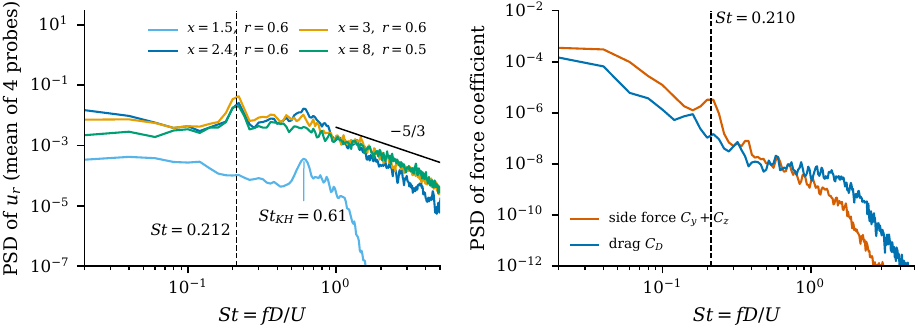}
    \caption{Fine wake mesh}
    \label{fig:finewake_psd}
  \end{subfigure}
  
\caption{PSD of $u_r$, mean of 4 probes at 90° spacing (left) and PSD of force histories for transitional flow over static sphere at $Re=3\,700$ simulated on the fine wake mesh.}
  \label{fig:sphere_psd}
\end{figure}

\begin{figure}
\centering
\includegraphics[width=0.9\linewidth]{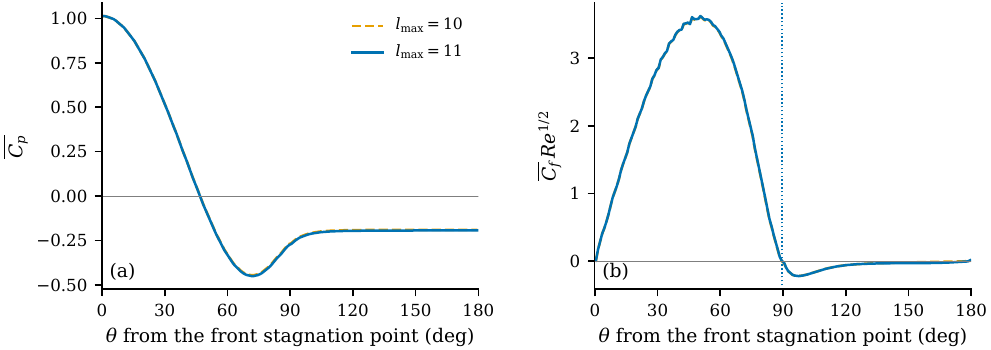}
\caption{Predicted surface $C_p$ and $C_f$ for transitional flow over static sphere at $Re_D=3\,700$.}
\label{fig:spherecpcfruns}
\end{figure}

In Figure~\ref{fig:figsphereq1iso}, we show the predicted $Q=1$ isosurface from simulation on the fine wake mesh as a visual demonstration of the transition in the wake. The predicted Strouhal number $St$ on both mesh is 0.212 as demonstrated in the power density spectra (PSD) at different probing locations in Figure~\ref{fig:sphere_psd}. Beyond near wake, from the PSD, a good resolution of $St$ to 1.3 can be observed on both meshes.
Simulation on the coarse wake mesh was not able to predict a clear $St_{KH}$ of the Kelvin--Helmholtz instability. $St_{KH}$ was predicted as 0.61 on the fine wake mesh. 
The predicted average surface $C_p$ and $C_d$ can be found in Figure~\ref{fig:spherecpcfruns}. 
Overall statistics are summarized in Table~\ref{tab:sphere-physics} with reference data.  The surface statistics are almost overlapping with each other which suggests whether KH instability is accurately captured does not impose a massive impact the the mean wall statistics, albeit the resolved instability fed upstream which led to $0.1^\circ$ later separation and a shorter bubble in the wake $L_r$.

The close-to-convergence $p$-refinement of present work and agreement with literature in Table~\ref{tab:sphere-physics} hence verifies the accuracy of the developed method for a static overset coupling with the distributed tree. We will discuss more about the efficiency of overset and mesh adaptation through distributed tree in next section.

\begin{figure}
  \centering
  \begin{subfigure}[t]{0.48\textwidth}
    \centering
    \includegraphics[width=\textwidth]{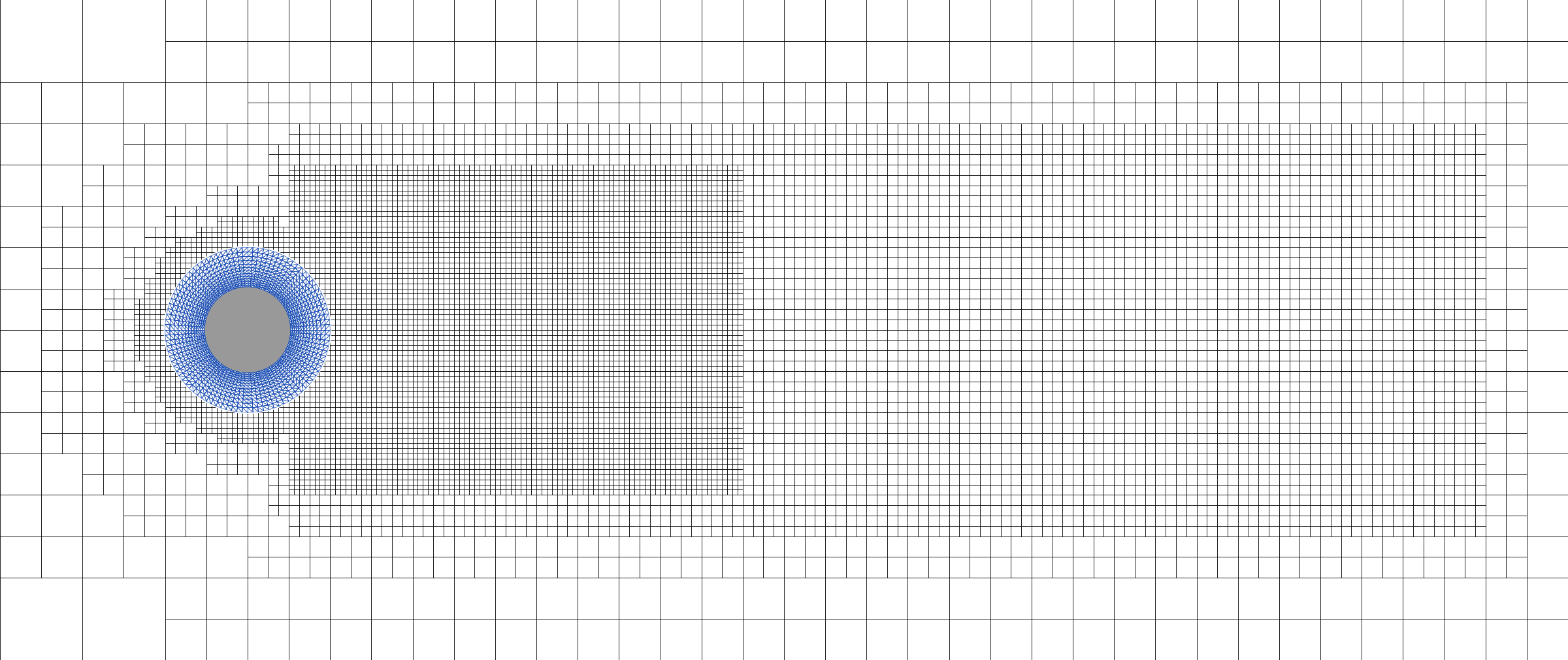}
    \caption{Coarse wake mesh}
    \label{fig:coarsewake}
  \end{subfigure}
  \hfill
  \begin{subfigure}[t]{0.48\textwidth}
    \centering
    \includegraphics[width=\textwidth]{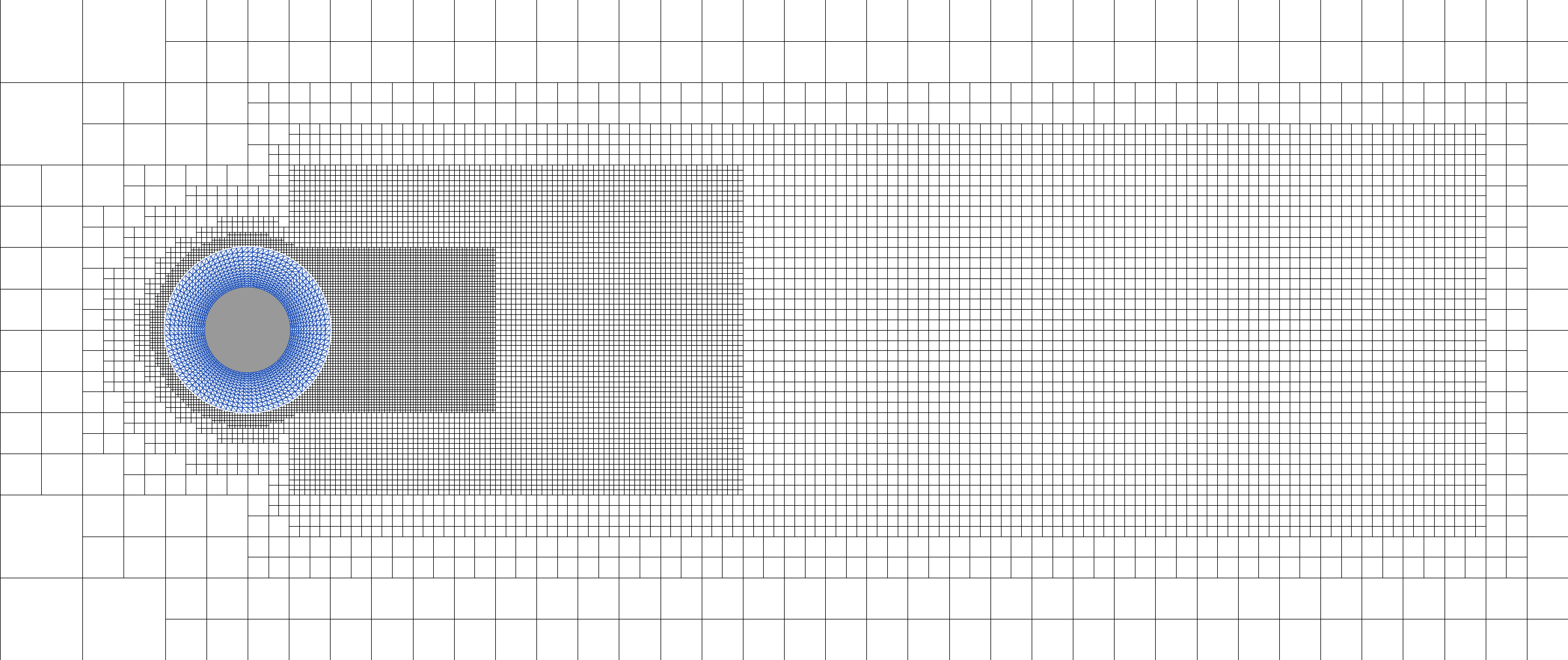}
    \caption{Fine wake mesh}
    \label{fig:finewake}
  \end{subfigure}
  \caption{Meshes for transitional flow over static sphere at $Re_D=3\,700$.}
  \label{fig:spheremeshes}
\end{figure}

\begin{table}
\centering
\caption{Tree setup of flow over static sphere at $Re_D=3\,700$. Top: overall tree information. Bottom: refinement region.}
\label{tab:sphere-tree}
\begin{tabular}{lrrrrr}
\toprule
near wake & $l_{\min}$ & $l_{\max}$ & coarsest leaf ($D$) & finest leaf ($D$) & leaves \\
\midrule
coarse  & 5 & 10 & 2.0 & 0.0625 & 588,064 \\
fine & 5 & 11 & 2.0 & 0.03125 & 973,176 \\
\bottomrule
\end{tabular}

\medskip
\begin{tabular}{llrrl}
\toprule
near wake & region & level & leaf width ($D$) & extent ($D$) \\
\midrule
coarse & band 1 & 10 & 0.0625 & within 0.25 of $r=D$ \\
   & band 2 & 9 & 0.125 & within 0.5 \\
   & band 3 & 8 & 0.25 & within 1.25 \\
   & box 1 & 9 & 0.125 & $x\in[0.5,15]$, $|y|,|z|\le2.5$ \\
   & box 2 & 10 & 0.0625 & $x\in[0.5,6]$, $|y|,|z|\le2$ \\
\midrule
fine & band 1 & 11 & 0.03125 & within 0.125 of $r=D$ \\
   & band 2 & 10 & 0.0625 & within 0.25 \\
   & band 3 & 9 & 0.125 & within 0.625 \\
   & box 1 & 9 & 0.125 & $x\in[0.5,15]$, $|y|,|z|\le2.5$ \\
   & box 2 & 10 & 0.0625 & $x\in[0.5,6]$, $|y|,|z|\le2$ \\
   & box 3 & 11 & 0.03125 & $x\in[0.5,3]$, $|y|,|z|\le1$ \\
\bottomrule
\end{tabular}
\end{table}

\begin{table}
\centering
\caption{Mean drag $C_D$, shedding Strouhal number $St$, separation angle
$\theta_s$ from the front stagnation point, base pressure $C_{pb}$ and recirculation length $L_r/D$
from the rear of the sphere for transitional flow over a static sphere at $Re_D=3\,700$.}
\label{tab:sphere-physics}
\footnotesize
\setlength{\tabcolsep}{3.5pt}
\begin{tabular}{llccccc}
\toprule
source & method & $St$ & $\theta_s$ ($^\circ$) & $C_D$ & $C_{pb}$ & $L_r/D$ \\
\midrule
present, L11 near wake & FR & 0.212 & 89.4 & 0.379 & $-0.193$ & 2.61 \\
present, L10 near wake & FR & 0.212 & 89.3 & 0.377 & $-0.191$ & 2.71 \\
\midrule
Rodriguez et al.\ \cite{rodriguez2011sphere} & DNS & 0.215 & 89.4 & 0.394 & $-0.207$ & 2.28 \\
Bazilevs et al.\ \cite{bazilevs:sphere} & DNS & 0.221 & 89.4 & 0.392 & $-0.207$ & 2.28 \\
Pal et al.\ \cite{pal:sphere} & DNS & 0.21 & 91.7 & 0.394 & $-0.215$ & 2.22 \\
Capuano et al.\ \cite{capuano:sphere} & DNS & 0.219 & 89.9 & 0.377 & -- & 2.67 \\
Zhang et al.\ \cite{zhang:sphere} & DNS & 0.220 & 89.8 & 0.375 & -- & 2.70 \\
\bottomrule
\end{tabular}
\end{table}

\clearpage
\subsection{Vertical axis wind turbine simulation}
\begin{figure}
\centering
\includegraphics[width=0.9\linewidth]{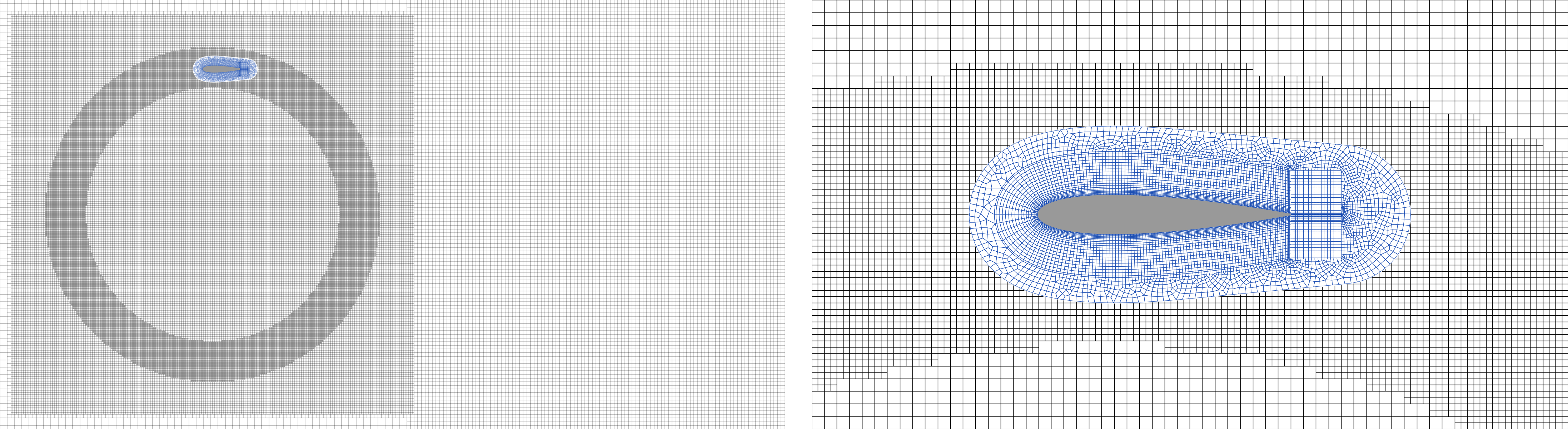}
\caption{Mesh used for VAWT simulations. Left: rotor and wake mesh; right: nearbody grids.}
  \label{fig:vawt_mesh}
\end{figure}

In this section, we are concerned with a vertical axis wind turbine (VAWT) simulation with single blade~\cite{ferreira2007jpcs, zanon2012vortex}.
The Reynolds number is defined as $Re=\frac{\rho\Omega R c}{\mu} = 5\times10^4$, where the tip speed ratio $\lambda=\Omega R /U_\infty = 2$ and $c=1$ is the chord length.
The inflow Mach number is $0.1$ and that of the blade is $0.2$.
The computational domain is defined in $[-40,62.4]\times[-51.2,51.2]\times[0,0.2]$.
The quarter chord of the blade rotate around the rotor center of radius $R=4c$ and the pivot sits at $(0.25,0,0)$.
The near body mesh has 68,880 quadratic hexhedral elements and 6,888 elements per span layer. The height of the first layer is $0.002c$. 
There are 14 in the inflation layer with growth rate 1.15 and 190 element along the wall.   The number of background leaves and total number of solution points at the end of simulation can be found in Table~\ref{tab:vawt-dofs}.
In Figure~\ref{fig:vawt_mesh}, we show the initial mesh setup without mesh adaptation. Table~\ref{tab:vawt-tree} contains the detailed tree setup for this initial mesh.
\begin{table}
  \centering
  \caption{VAWT mesh size at the end of the implicit runs. Background leaves include the blanked
  hole cells. The near body is the same 68,880 hexahedra in every run.}
  \label{tab:vawt-dofs}
  \medskip
  \begin{tabular}{lrrrr}
  \toprule
  Case & \begin{tabular}[b]{@{}r@{}}Background\\leaves\end{tabular} & \begin{tabular}[b]{@{}r@{}}Background\\points\end{tabular} & \begin{tabular}[b]{@{}r@{}}Near-body\\points\end{tabular} &
  \begin{tabular}[b]{@{}r@{}}Total\\points\end{tabular} \\
  \midrule
  $p=2$ adaptive & 325,354 & 8.78M & 1.86M & 10.64M \\
  $p=2$ non-adaptive & 818,840 & 22.11M & 1.86M & 23.97M \\
  \midrule
  $p=3$ adaptive & 336,043 & 21.51M & 4.41M & 25.91M \\
  $p=3$ non-adaptive & 818,840 & 52.41M & 4.41M & 56.81M \\
  \bottomrule
  \end{tabular}
  \end{table}

 \begin{table}
  \centering
  \caption{VAWT, initial tree setup for non-adaptive simulations. Bands are measured from the cutting
  surface of the near-body mesh and move with the blade. Top: overall tree information. Bottom: refinement region.}
  \label{tab:vawt-tree}
  \begin{tabular}{rrrrrrrr}
  \toprule
  $l_{\min}$ & $l_{\max}$ & coarsest leaf ($c$) & finest leaf ($c$) & L9 & L10 & L11 & L12 \\
  \midrule
  9 & 12 & 0.2 & 0.025 & 253,244 & 46,780 & 149,152 & 369,664 \\
  \bottomrule
  \end{tabular}

  \medskip
  \begin{tabular}{lrrl}
  \toprule
  region & level & leaf width ($c$) & extent ($c$) \\
  \midrule
  band 1 & 12 & 0.025 & within 0.1 of the cutting surface \\
  band 2 & 11 & 0.05 & within 0.2 \\
  band 3 & 10 & 0.1 & within 0.5 \\
  rotor ring & 12 & 0.025 & $3.5\le r\le4.6$ about the rotor centre \\
  rotor box & 11 & 0.05 & $x\in[-5.25,5.75]$, $y\in[-5.5,5.5]$ \\
  wake box & 10 & 0.1 & $x\in[5.75,25]$, $y\in[-6,6]$ \\
  \bottomrule
  \end{tabular}
  \end{table}

We used $\mathbb{P}^2$ FR-DG to simulate the fluid for 5 revolutions and $\mathbb{P}^3$ 
solution restarted from the 5th revolution of $\mathbb{P}^2$ solution for another 3 revolutions.
For both polynomials, the last 2 revolutions were used for statistics comparison.
For this problem, the near body mesh that wraps up the C-grid suffered from under-resolution instabilities due to aliasing errors.
We turned on over-integration of inviscid volumetric terms for nearbody grids for both $\mathbb{P}^2$ and $\mathbb{P}^3$ solutions. 
At $\mathbb{P}^3$, the near-body solver used the $\sigma$ subgrid-scale (SGS) model of~\cite{nicoud2011sigma}
 to further stabilize the simulation. 
The eddy viscosity of $\sigma$-SGS model is defined as
  \begin{equation}
    \nu_t = (C_\sigma \Delta)^2 D_\sigma, \qquad
    D_\sigma = \frac{\sigma_3(\sigma_1-\sigma_2)(\sigma_2-\sigma_3)}{\sigma_1^2},
  \end{equation}
  where $\sigma_1 \ge \sigma_2 \ge \sigma_3 \ge 0$ are the singular values of the resolved velocity-gradient tensor. 
We use $C_\sigma = 1.35$ \cite{nicoud2011sigma}. The filter width is $\Delta = h/(p+1)$, where $h={V}^{1/3}$ is the element size.
No over integration and SGS modeling were used for the background mesh.
In addition, we observed that there was one instability mode at larger time step which was not caused by under-resolved aliasing errors as we tried stronger SGS dissipation on both grids plus over integration on both grids without any luck. The instability occurred when one time step the blade travel over half width of the cutting band leaf width. The underlying mechanism is not understood and we suspect under larger travel the blanking and unblanking introduced some entropy instability modes which could not be damped. The upper limit of time steps of ESDIRK2 was capped by this instability instead of Newton convergence.

ESDIRK2 was used to drive the simulation for force statistics collection and SSP-RK3 was particularly used for performance study of the developed methods.
The time step size for ESDIRK2 was about $0.179^\circ$ per step.
For SSP-RK3, we used a conservative time step $2.44e-4^\circ$ and $1.25e-4^\circ$ for explicit $\mathbb{P}^2$ and $\mathbb{P}^3$, determined by bisecting the trial step step to find 
the largest value which remained stable in 5000 steps.
Timing statistics for performance study were collected with 30 adaptation events. That is 3000 steps for SSP-RK3 and 60 steps for ESDIRK2.
We do not intend to study how much faster ESDIRK2 is compared to SSP-RK3 in this work. On the available hardware, explicit methods are prohibitively expensive, 
especially for $\mathbb{P}^3$, to get any meaningful force predictions in time before we claim any speedup under certain tolerances.
The time composition of different parts of the solver, especially the cost of distributed linear
 tree adaptation and dynamic overset update relative to the total runtime is more informative for broader
 readers as we have not disclosed the preconditioner used in this paper.

\begin{figure}
\centering
\includegraphics[width=0.9\linewidth]{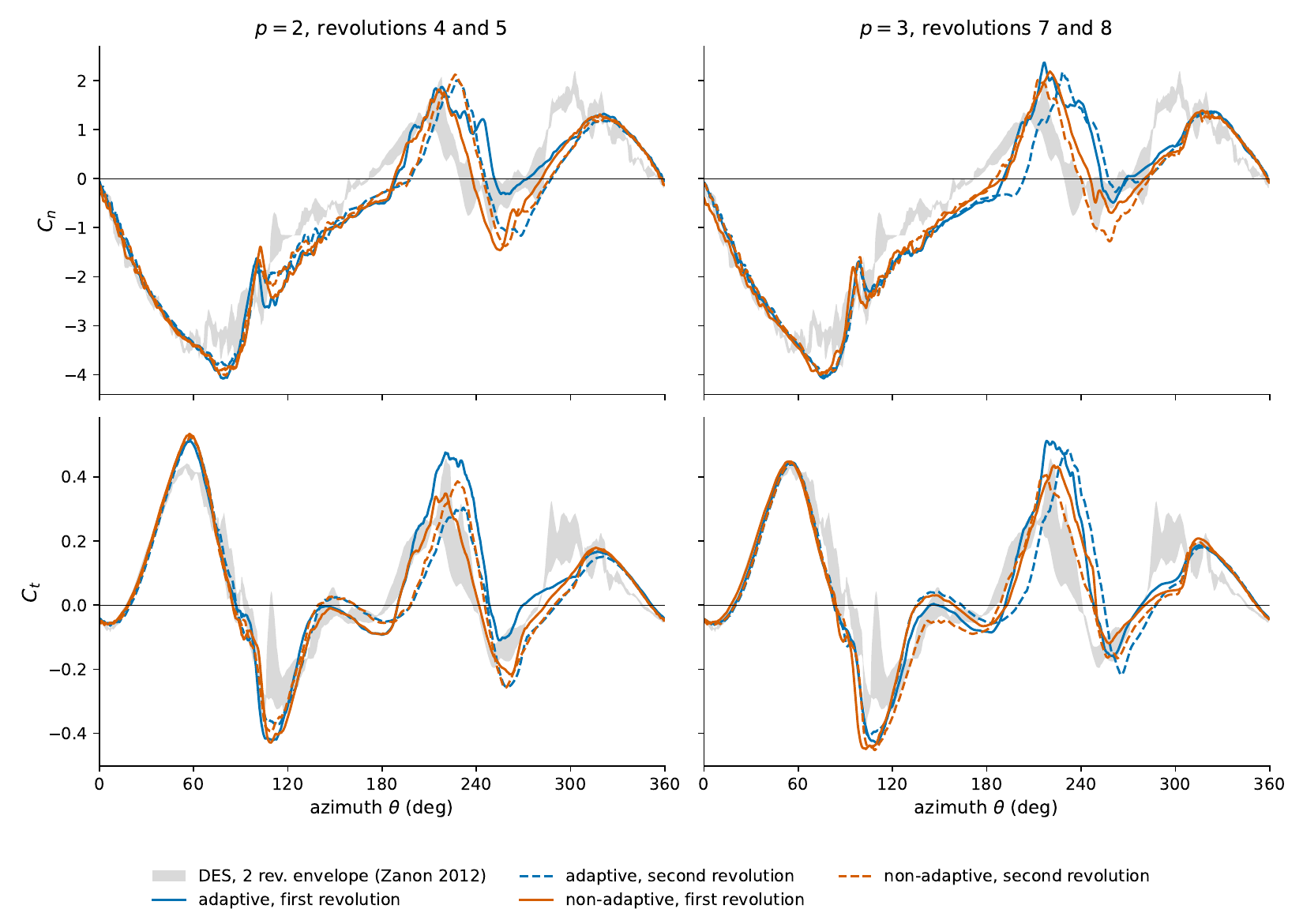}
\caption[]{Predictions of tangential $C_t$ and normal $C_n$ body forces for VAWT. Reference digitalised from~\cite{zanon2012vortex}.}
\label{fig:figvawtforces}
\end{figure}

\begin{figure}
  \centering
  \begin{subfigure}[t]{\textwidth}
    \centering
    \includegraphics[width=\textwidth]{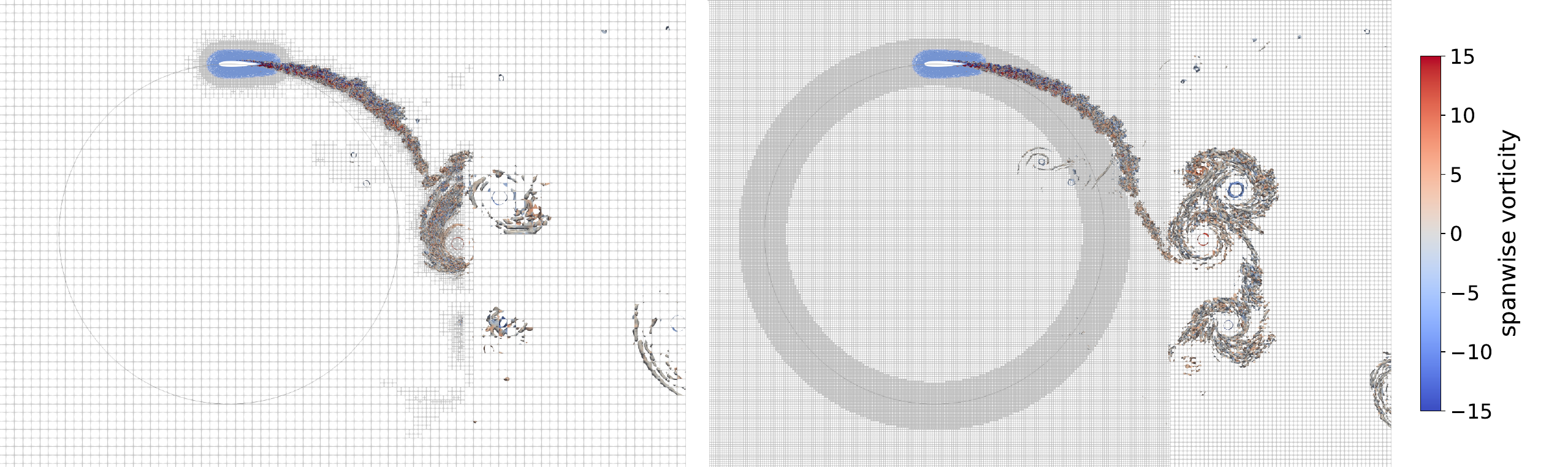}
    \caption{Top view}
    \label{fig:vawtqisotop}
  \end{subfigure}
  \hfill
  \begin{subfigure}[t]{\textwidth}
    \centering
    \includegraphics[width=\textwidth]{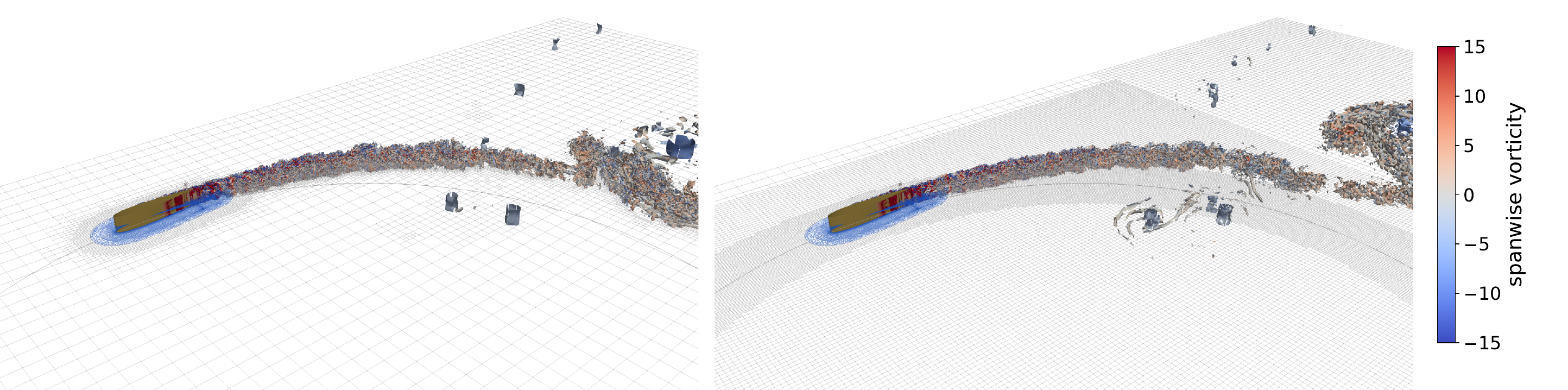}
    \caption{Oblique view}
    \label{fig:vawqisooblique}
  \end{subfigure}
  
\caption{Isosurface $Q=2$ for $\mathbb{P}^3$ solution of VAWT with and without adaptation at 8th revolution.}
  \label{fig:vawt_q}
\end{figure}

For simulation that had mesh adaptation on in the background mesh, a truncation-error based adaptation was used~\cite{kompenhans2016adaptation}. 
For each background cell $K$ the indicator is the truncation error of the degree-$p$
  representation, estimated by lowering the degree by one:
  \begin{equation}
    \tau_K = \Bigl\| \mathbf{R}(\mathbf{u}) - \mathbf{R}\bigl(\Pi_{p-1}\mathbf{u}\bigr) \Bigr\|_{K}
    \label{eq:tau}
  \end{equation}
  where $\mathbf{R}$ is the full right-hand side of the semi-discrete system,
  and $\Pi_{p-1}$ removes the highest Legendre mode in each direction. A cell is
  marked for refinement if
  \begin{equation}
    \tau_K > \alpha_{\mathrm{r}} \max_{K'} \tau_{K'}, \qquad \alpha_{\mathrm{r}} = 0.1,
  \end{equation}
  and for coarsening if
  \begin{equation}
    \tau_K < \alpha_{\mathrm{c}} \max_{K'} \tau_{K'}, \qquad \alpha_{\mathrm{c}} = 0.005,
  \end{equation}
  where the maximum is taken over all cells of the background. Refinement driven by the indicator is confined to a box around the rotor,
  $-5.25 \le x \le 5.75$, $-5.5 \le y \le 5.5$, over the full span. Inside the box the indicator may refine cells
  up to level 12, the finest level of the background; outside it the indicator may
  only coarsen, down to level 9. 
On top of the indicator, a geometric floor keeps the background fine around the
  near body. Let $d$ be the distance of a cell from the outer boundary of the near-body
  grid, evaluated at the blade position of the current adaptation pass, and let
  $h_{\mathrm{min}} = 0.025$ be the cell size at the finest level. A cell is held at
  least at level
  \begin{equation}
    \ell_{\min}(d) =
    \begin{cases}
      12, & d \le 7\,h_{\mathrm{min}},\\
      11, & 7\,h_{\mathrm{min}} < d \le 9\,h_{\mathrm{min}},\\
      10, & 9\,h_{\mathrm{min}} < d \le 13\,h_{\mathrm{min}},
    \end{cases}
  \end{equation}
  and cells inside the band may not coarsen. 
For ESDIRK2, the averaged computational cost per revolution of $\mathbb{P}^2$ with and without adaptation was 1.0h and 1.65h respectively and that of $\mathbb{P}^3$ was 2.7h and 4.25h using 8 GPUs. 
The predicted forces are documented in Figure~\ref{fig:figvawtforces}. 
Our predicted forces are in alignment with the DES results from reference~\cite{zanon2012vortex} with noticeable differences.
The peak values of the first 3 quarters are higher and the last quarter is lower than reference.
Possibly due to the fact that more scales were resolved in wall resolved ILES than DES. 
$\mathbb{P}^2$ and $\mathbb{P}^3$ with and without adaptation showing converged results for $-60^\circ$ to $150^c$ while the rest exhibits variations where the rotor heavily interacting with incoming turbulence.
And a snapshot of the instantaneous iso-surface of $Q=2$ can be found in Figure~\ref{fig:vawt_q}.
Adaptive simulation with $\mathbb{P}^3$ changed the phase of the major vortex pair and smeared small structures away from the refined band.
This is indeed a manifestation of the weakness of the used adaptation indicator.

In Table~\ref{tab:vawt-composition}, we illustrate the time composition of different component of the developed
 solver for $\mathbb{P}^2$ and $\mathbb{P}^3$ with and without adaptation, running on 8 GPUs.
For explicit methods, the solver time made up 59.3\% and 59.4\% of the total runtime of one RK step for $\mathbb{P}^2$ and $\mathbb{P}^3$ without mesh adaptation. 
For reference, in~\cite{crabill2018directcut}, when simulating a golf ball, 
solver time of a five stage 4th order RK was reported to be 47.5\% and 60\% of the total runtime for $\mathbb{P}^4$ and $\mathbb{P}^5$. 
When adaptation was enabled, the solver's share of the total runtime decreased to 45.8\% and 48.5\% for   $\mathbb{P}^2$ and $\mathbb{P}^3$, respectively.
This is due to the reduction of interior solution points where the load of overset remains the same.
The cost of overset couling is decomposed into two buckets: one for connectivity (donor identification) and one for fringe exchange. 
Consistent with reported by~\cite{crabill2018directcut}, connectivity dominates. In contrast, hole cutting only took 3.5\% to 5.4\% percent of runtime per step for SSP-RK3 and 
0.7\% to 1.3\% percent for ESDIRK2.
The cheap hole cut cost for a explicit method is credited to our reuse policy and we observed 95.6\% reuse of hole-cut for SSP-RK3 and 0\% for ESDIRK2. 
Mesh adaptation, done per one hundred steps for SSP-RK3 and per two steps for ESDIRK2, is considered negligible.   
It is less than 1\% and less than 3\% for SSP-RK3 and ESDIRK2, respectively.
Overall, for ESDIRK2, solver time dictates the runtime and it is over 93.5\% and 97.4\% for adaptive and non-adaptive runs.

\begin{table*}
\centering
\caption{VAWT step composition: share of the step in percent, ms per step in parentheses, mean over ranks of the timed window. }
\label{tab:vawt-composition}
\medskip
\resizebox{\textwidth}{!}{%
\begin{tabular}{lrrrrrrrr}
\toprule
Case & \begin{tabular}[b]{@{}r@{}}Total\\(ms)\end{tabular} & Solver & \begin{tabular}[b]{@{}r@{}}Overset\\coupling\end{tabular} & \begin{tabular}[b]{@{}r@{}}$\hookrightarrow$\\connectivity\end{tabular} & \begin{tabular}[b]{@{}r@{}}$\hookrightarrow$ fringe\\exchange\end{tabular} & \begin{tabular}[b]{@{}r@{}}Hole\\cut\end{tabular} & Adaptation & Other \\
\midrule
\begin{tabular}[t]{@{}l@{}}$p=2$ adaptive,\\explicit\end{tabular} & 30.79 & \begin{tabular}[t]{@{}r@{}}45.8\%\\(14.09)\end{tabular} & \begin{tabular}[t]{@{}r@{}}43.3\%\\(13.34)\end{tabular} & \begin{tabular}[t]{@{}r@{}}40.8\%\\(12.57)\end{tabular} & \begin{tabular}[t]{@{}r@{}}2.5\%\\(0.77)\end{tabular} & \begin{tabular}[t]{@{}r@{}}5.4\%\\(1.66)\end{tabular} & \begin{tabular}[t]{@{}r@{}}0.6\%\\(0.20)\end{tabular} & \begin{tabular}[t]{@{}r@{}}4.9\%\\(1.50)\end{tabular} \\[3pt]
\begin{tabular}[t]{@{}l@{}}$p=2$ non-adaptive,\\explicit\end{tabular} & 46.60 & \begin{tabular}[t]{@{}r@{}}59.3\%\\(27.64)\end{tabular} & \begin{tabular}[t]{@{}r@{}}29.6\%\\(13.78)\end{tabular} & \begin{tabular}[t]{@{}r@{}}28.0\%\\(13.07)\end{tabular} & \begin{tabular}[t]{@{}r@{}}1.5\%\\(0.70)\end{tabular} & \begin{tabular}[t]{@{}r@{}}5.3\%\\(2.47)\end{tabular} & -- & \begin{tabular}[t]{@{}r@{}}5.8\%\\(2.71)\end{tabular} \\[3pt]
\begin{tabular}[t]{@{}l@{}}$p=3$ adaptive,\\explicit\end{tabular} & 51.79 & \begin{tabular}[t]{@{}r@{}}48.5\%\\(25.13)\end{tabular} & \begin{tabular}[t]{@{}r@{}}41.4\%\\(21.45)\end{tabular} & \begin{tabular}[t]{@{}r@{}}38.6\%\\(19.99)\end{tabular} & \begin{tabular}[t]{@{}r@{}}2.8\%\\(1.46)\end{tabular} & \begin{tabular}[t]{@{}r@{}}3.6\%\\(1.87)\end{tabular} & \begin{tabular}[t]{@{}r@{}}0.6\%\\(0.29)\end{tabular} & \begin{tabular}[t]{@{}r@{}}5.9\%\\(3.06)\end{tabular} \\[3pt]
\begin{tabular}[t]{@{}l@{}}$p=3$ non-adaptive,\\explicit\end{tabular} & 81.59 & \begin{tabular}[t]{@{}r@{}}59.4\%\\(48.48)\end{tabular} & \begin{tabular}[t]{@{}r@{}}30.0\%\\(24.48)\end{tabular} & \begin{tabular}[t]{@{}r@{}}28.2\%\\(23.02)\end{tabular} & \begin{tabular}[t]{@{}r@{}}1.8\%\\(1.46)\end{tabular} & \begin{tabular}[t]{@{}r@{}}3.5\%\\(2.83)\end{tabular} & -- & \begin{tabular}[t]{@{}r@{}}7.1\%\\(5.81)\end{tabular} \\
\midrule
\begin{tabular}[t]{@{}l@{}}$p=2$ adaptive,\\implicit\end{tabular} & 1849.2 & \begin{tabular}[t]{@{}r@{}}93.5\%\\(1728.8)\end{tabular} & \begin{tabular}[t]{@{}r@{}}1.5\%\\(27.6)\end{tabular} & \begin{tabular}[t]{@{}r@{}}1.1\%\\(19.9)\end{tabular} & \begin{tabular}[t]{@{}r@{}}0.4\%\\(7.8)\end{tabular} & \begin{tabular}[t]{@{}r@{}}1.3\%\\(24.0)\end{tabular} & \begin{tabular}[t]{@{}r@{}}2.6\%\\(48.2)\end{tabular} & \begin{tabular}[t]{@{}r@{}}1.1\%\\(20.6)\end{tabular} \\[3pt]
\begin{tabular}[t]{@{}l@{}}$p=2$ non-adaptive,\\implicit\end{tabular} & 3190.7 & \begin{tabular}[t]{@{}r@{}}97.4\%\\(3106.5)\end{tabular} & \begin{tabular}[t]{@{}r@{}}0.9\%\\(29.1)\end{tabular} & \begin{tabular}[t]{@{}r@{}}0.6\%\\(19.6)\end{tabular} & \begin{tabular}[t]{@{}r@{}}0.3\%\\(9.5)\end{tabular} & \begin{tabular}[t]{@{}r@{}}0.7\%\\(22.8)\end{tabular} & -- & \begin{tabular}[t]{@{}r@{}}1.0\%\\(32.3)\end{tabular} \\[3pt]
\begin{tabular}[t]{@{}l@{}}$p=3$ adaptive,\\implicit\end{tabular} & 4379.5 & \begin{tabular}[t]{@{}r@{}}95.3\%\\(4174.6)\end{tabular} & \begin{tabular}[t]{@{}r@{}}1.1\%\\(49.9)\end{tabular} & \begin{tabular}[t]{@{}r@{}}0.8\%\\(36.3)\end{tabular} & \begin{tabular}[t]{@{}r@{}}0.3\%\\(13.6)\end{tabular} & \begin{tabular}[t]{@{}r@{}}1.1\%\\(48.4)\end{tabular} & \begin{tabular}[t]{@{}r@{}}1.5\%\\(65.4)\end{tabular} & \begin{tabular}[t]{@{}r@{}}0.9\%\\(41.1)\end{tabular} \\[3pt]
\begin{tabular}[t]{@{}l@{}}$p=3$ non-adaptive,\\implicit\end{tabular} & 7525.7 & \begin{tabular}[t]{@{}r@{}}97.9\%\\(7366.0)\end{tabular} & \begin{tabular}[t]{@{}r@{}}0.6\%\\(44.5)\end{tabular} & \begin{tabular}[t]{@{}r@{}}0.4\%\\(30.9)\end{tabular} & \begin{tabular}[t]{@{}r@{}}0.2\%\\(13.6)\end{tabular} & \begin{tabular}[t]{@{}r@{}}0.8\%\\(62.4)\end{tabular} & -- & \begin{tabular}[t]{@{}r@{}}0.7\%\\(52.8)\end{tabular} \\
\bottomrule
\end{tabular}%
}
\end{table*}

We also did a strong scalability study for the developed methods. 
Details can be found in Table~\ref{tab:vawt-scaling}. Note that for those ones could not fit in one rank, the baseline was adjusted accordingly.
For SSP-RK3, the overall efficiency decreased to 0.49 and 0.50 for adaptive $\mathbb{P}^2$ and $\mathbb{P}^3$. And it held at 0.65 and 0.73 with adaptation off from one rank to eight ranks. However, under the hood, the efficiency of RHS/solver part is excellent with a lowest value of 0.85 for $\mathbb{P}^2$ with adaptation on. Higher efficiency without adaptation is expected as there are more interior work. 
The penalty is mainly from overset while the efficiency of adaptation alone is above that of the entire method.
We balance the RHS load for both nearbody grid and background grid based on degrees of freedom. 
This does not yield to balance of each grid.
The near body BVH hence has different sizes which leads to imblances searching work for donor identification.
Note that on the avaliable hardware, GPUs are connected by PCIE and MPI data exchanged are done through host via pinned memory.
For ESDIRK2, the efficiency from 4 ranks to 8 ranks holds at 0.9.
On advanced hardware with better inter connection, the efficiency could further improve.
We are not very concerned with the efficiency. For ESDIRK2, the current code is able to handle roughly 60M solution points on the nearbody grid or 100M solution points on background grid while the total 
available RAM is 96GB.
Given advanced hardware such as eight B300 cards with 288GB RAM each,  we could handle 1.44B solution points for near body grid or  2.4B solutions points on the background.
The inter-card communication would thereafter be trivial when cards are filled with workloads.

\begin{table}
\centering
\caption{VAWT strong scaling. Speedup $S$ and efficiency $E$ of the mean wall time, of the solver time and of the adaptation pass, against the smallest card count that fits.}
\label{tab:vawt-scaling}
\scriptsize
\setlength{\tabcolsep}{2.5pt}
\begin{tabular}{lrrrrrrrrrrrr}
\toprule
 & & \multicolumn{2}{c}{wall (ms)} & solver & hole & adapt & \multicolumn{2}{c}{wall} & \multicolumn{2}{c}{solver} & \multicolumn{2}{c}{adapt} \\
\cmidrule(lr){3-4}\cmidrule(lr){8-9}\cmidrule(lr){10-11}\cmidrule(lr){12-13}
case & cards & mean & median & ms & ms & ms/pass & $S$ & $E$ & $S$ & $E$ & $S$ & $E$ \\
\midrule
\multicolumn{13}{l}{\emph{explicit SSP-RK3}} \\
\midrule
$p=2$ & 1 & 117.9 & 114.0 & 93.8 & 5.79 & 88.0 & 1.00 & 1.00 & 1.00 & 1.00 & 1.00 & 1.00 \\
adaptive & 2 & 70.6 & 68.0 & 48.1 & 3.39 & 60.2 & 1.67 & 0.83 & 1.95 & 0.98 & 1.46 & 0.73 \\
 & 4 & 44.6 & 42.9 & 25.8 & 2.32 & 36.9 & 2.64 & 0.66 & 3.64 & 0.91 & 2.38 & 0.60 \\
 & 8 & 30.3 & 27.8 & 13.9 & 1.64 & 20.3 & 3.89 & 0.49 & 6.77 & 0.85 & 4.33 & 0.54 \\
\midrule
$p=2$ & 1 & 237.7 & 234.1 & 201.4 & 10.19 & -- & 1.00 & 1.00 & 1.00 & 1.00 & -- & -- \\
non-adaptive & 2 & 132.0 & 129.7 & 102.2 & 6.50 & -- & 1.80 & 0.90 & 1.97 & 0.99 & -- & -- \\
 & 4 & 75.0 & 73.5 & 52.1 & 4.22 & -- & 3.17 & 0.79 & 3.86 & 0.97 & -- & -- \\
 & 8 & 45.7 & 43.4 & 27.3 & 2.37 & -- & 5.20 & 0.65 & 7.37 & 0.92 & -- & -- \\
\midrule
$p=3$ & 1 & 219.7 & 213.9 & 177.4 & 6.93 & 141.6 & 1.00 & 1.00 & 1.00 & 1.00 & 1.00 & 1.00 \\
adaptive & 2 & 130.8 & 126.7 & 89.9 & 4.63 & 88.8 & 1.68 & 0.84 & 1.97 & 0.99 & 1.59 & 0.80 \\
 & 4 & 83.0 & 80.8 & 48.1 & 3.17 & 55.1 & 2.65 & 0.66 & 3.69 & 0.92 & 2.57 & 0.64 \\
 & 8 & 54.6 & 51.8 & 25.8 & 2.00 & 29.5 & 4.02 & 0.50 & 6.88 & 0.86 & 4.80 & 0.60 \\
\midrule
$p=3$ & 2 & 222.4 & 219.7 & 173.9 & 7.16 & -- & 1.00 & 1.00 & 1.00 & 1.00 & -- & -- \\
non-adaptive & 4 & 124.4 & 122.3 & 87.5 & 4.54 & -- & 1.79 & 0.89 & 1.99 & 0.99 & -- & -- \\
 & 8 & 75.7 & 72.8 & 45.5 & 2.64 & -- & 2.94 & 0.73 & 3.82 & 0.95 & -- & -- \\
\midrule
\multicolumn{13}{l}{\emph{implicit ESDIRK2}} \\
\midrule
$p=2$ & 4 & 3202.7 & 3202.7 & 3057.5 & 28.97 & 83.9 & 1.00 & 1.00 & 1.00 & 1.00 & 1.00 & 1.00 \\
adaptive & 8 & 1781.5 & 1775.5 & 1677.2 & 23.73 & 71.5 & 1.80 & 0.90 & 1.82 & 0.91 & 1.17 & 0.59 \\
\midrule
$p=2$ & 4 & 5659.9 & 5637.0 & 5591.6 & 36.85 & -- & 1.00 & 1.00 & 1.00 & 1.00 & -- & -- \\
non-adaptive & 8 & 3184.5 & 3148.8 & 3104.3 & 23.58 & -- & 1.78 & 0.89 & 1.80 & 0.90 & -- & -- \\
\bottomrule
\end{tabular}
\end{table}
In addition to RAM consumption differences, one noteworthy comparison is the cost per solution point per RHS evaluation for near-body and background grids. 
Details can be found in Table~\ref{tab:vawt-rhs-point}. In the background grid, geometric information is directly decoded from Morton ID, and metric terms are cell constant. RHS kernels hence need to load less from global memory and perform less computation and subsequently, the cost per solution point is $1.5\times$ and $2.2\times$ cheaper for the background mesh.
Furthermore, because no metric data need to be stored, the background tree incurs a lower memory overhead.
This ubiquitous feature of linear tree background grids makes larger problem size considered in this work more affordable.
Note that SGS was not turned on for this test as the timing results was collected for 3000 steps, in which the simulation remained stable.

\begin{table}
\centering
\caption{VAWT right-hand-side cost per solution point and SSP-RK3 stage on single rank. Over integration on and SGS off for both grids.}
\label{tab:vawt-rhs-point}
\begin{tabular}{lrrrrr}
\toprule
 & \multicolumn{2}{c}{points ($10^6$)} & \multicolumn{2}{c}{ns per point per stage} & \\
\cmidrule(lr){2-3}\cmidrule(lr){4-5}
case & background & near body & background & near body & ratio \\
\midrule
$p=2$ adaptive & 8.5 & 1.86 & 2.88 & 4.31 & 1.5 \\
$p=2$ non-adaptive & 21.8 & 1.86 & 2.89 & 4.44 & 1.5 \\
$p=3$ adaptive & 20.9 & 4.41 & 2.10 & 4.54 & 2.2 \\
\bottomrule
\end{tabular}
\end{table}

\clearpage

\section{Conclusions}
In this work, we extend single-GPU h-adaptive FR to mutli-GPU systems coupled with an overset approach to handle wall bounded turbulent flows. 
GPU-native algorithms are developed for 2:1 balance and point-to-point data migration.
A level set based approach is developed for hole cut and reuse to save the computational cost.
Connectivity is the dominating factor for the overset methodology.
A static overset setup was used to verify the correctness of the developed method for transitional flow over a sphere. The VAWT case is used to systematically analyze the efficiency of developed methods.
Performing adaptation per 100 steps for explicit SSP-RK3, adaptation cost is trivial, which takes less than 1\% of total time. And when done every 2 steps for implicit ESDIRK2, adaptation cost is still well below 3\%. 
For SSP-RK3, overset is a significant portion of the runtime, where connectivity could reach 43.3\% of the runtime when the total number of solution points is small. Remarkably, our hole cut and reuse policy get hole cut well under 6\% for SSP-RK3.
Overall, implicit time stepping overshadows the cost of overset and mesh adaptation, where solver time at least makes up 93.5\% of the runtime for problems considered in this study.
\section*{Funding}
The author declares that no funds, grants, or other support were received during the preparation of this manuscript.
\section*{Competing Interests }
The author declares that he has no known competing financial interests or personal relationships that could have appeared to influence the work reported in this paper.

\clearpage
\bibliographystyle{elsarticle-num}
\bibliography{refs}

\end{document}